# Physics and applications of single-shot emission zone reconstruction in organic light-emitting diodes

Jinwon Jun[1*], Kwangmo Yang[1*], Ingyu Woo[1*], and Jaesang Lee[1†]

[1]Department of Electrical and Computer Engineering, Inter-University Semiconductor Research Center, Seoul National University, Seoul 08826, Republic of Korea

[†]Corresponding author: jsanglee@snu.ac.kr

[*]These authors contributed equally.

## Abstract

In organic light-emitting diodes (OLEDs), the emission zone (EZ)—the spatial distribution of radiatively recombining excitons—governs efficiency, emission spectrum, and operational stability, yet identifying it within the multilayer cavity structure remains challenging. The sensing-layer method is invasive, laborious, and demanding for top-emitting and tandem OLEDs—important display architectures. Spectral decomposition avoids sensing layers, but multi-angle implementations require complex measurements, and single-spectrum implementations, demonstrated for specific stacks, leave general validity conditions undefined. Here, we identify when such reconstruction remains valid and build on it to present Single-Shot Spectral Decomposition (S3D). S3D tunes only the thickness of a charge transport layer (CTL), keeping its material unchanged, to let cavity interference encode exciton position in the emission spectrum. This is enabled by the *injection-limited EZ invariance principle*: when interfacial injection barriers are $\gtrsim 0.2$ eV, the EZ remains nearly unchanged even when the CTL is thickened beyond 200 nm. Tikhonov-regularized inversion then recovers the EZ from the single spectrum without assuming a predefined shape. We cross-validate S3D against the sensing-layer method in blue thermally activated delayed fluorescent OLEDs and demonstrate it in top-emitting, tandem, red phosphorescent, and narrowband OLEDs. S3D offers a non-invasive platform for mapping excited states in microcavity electroluminescent devices.

# 1. Introduction

Determining where light is generated within multilayer emissive cavities remains a central challenge in optoelectronics. In multilayer electroluminescent (EL) devices—including organic light-emitting diodes (OLEDs)[1], quantum-dot (QD)[2,3], perovskite[4,5], and crystalline semiconductor LEDs[6,7]—the spatial distribution of excited states is determined by the complex interplay of charge injection, transport, and confinement. This distribution in turn governs internal quantum efficiency, optical outcoupling efficiency, and operational stability[8-10]. Experimentally resolving it is therefore essential for understanding and optimizing device performance.

OLEDs illustrate the importance of this distribution well. Beyond conventional displays, they are increasingly used in spatial computing and automotive infotainment systems[11,12]. These applications demand sustained operation at high luminance, where performance is often limited by efficiency roll-off[13-16] and accelerated molecular degradation[8,17-19], both strongly influenced by bimolecular annihilation processes whose rates increase superlinearly with local exciton density. Because these losses grow as excitons become concentrated, mapping the emission zone (EZ)—the spatial distribution of radiatively recombining excitons across the emission layer (EML)—is essential for suppressing loss channels and approaching the intrinsic limits of efficiency and lifetime[20].

The EZ cannot be imaged directly: the EML is typically 10–50 nm thick, far below the optical diffraction limit (~200 nm)[21]. The widely used sensing-layer method instead inserts an ultrathin ($\leq$ 2 nm) probe layer at a chosen position in the EML[10,22,23]. Because the probe emits at lower energy than the EML, the probe emission can be spectrally separated and used to sample the local exciton density. Although reliable in simple architectures[10], the method modifies the EML itself and is labor-intensive, requiring a large series of devices with the probe inserted at different positions to extract a single EZ profile.

The sensing-layer method is also ill-suited to many important architectures. In top-emitting OLEDs, strong cavity interference obscures the probe signal; in red-emitting devices, the lower-energy requirement for the probe pushes its emission into the infrared, where non-radiative losses make suitable dopants scarce[24]; in solution-processed devices, wet-casting of the EML as a single layer makes insertion of a discrete probe layer impractical; and in tandem devices, increasingly adopted in high-end IT displays, resolving every emissive stack would require a prohibitive number of fabrications. These limitations have called for a non-invasive, high-throughput EZ characterization method broadly applicable to modern device architectures.

Spectral decomposition offers a non-invasive alternative[21,25-29]. In OLEDs with a reflective electrode, the components of exciton emission traveling toward the substrate and reflected by the electrode interfere, making the outcoupled spectrum depend primarily on the exciton's distance from the reflective electrode. The measured EL spectrum ($I_{\mathrm{EL}}$) can therefore be expressed as a weighted sum of outcoupled emission spectra ($I_{\mathrm{ex}}(x_i)$) of excitons at positions $x_i$ across the EML, with weights ($N(x_i)$) corresponding to the local exciton density:

$$I_{\mathrm{EL}} = \sum_{i=1}^{n} N(x_i) I_{\mathrm{ex}}(x_i). \tag{1}$$

Recovering $N(x)$—the EZ—thus amounts to decomposing $I_{\mathrm{EL}}$ into these position-dependent components ($I_{\mathrm{ex}}(x_i)$). Although conceptually straightforward, this decomposition (inverting **Eq. (1)**) is ill-posed because neighboring positions yield highly similar spectra[21]; small experimental noise can therefore cause large errors in the reconstructed EZ. Spectral distinguishability, the degree to which spectra from neighboring positions differ, can be enhanced by acquiring $I_{\mathrm{EL}}$ at multiple angles and polarization states, but this approach demands a precisely aligned optical setup and is susceptible to systematic errors[21,27,28].

Mac Ciarnáin *et al*. instead enhanced spectral distinguishability by engineering the cavity in order to reconstruct the EZ from a single normal-direction EL spectrum[30]. They employed a “dark” OLED, a low-outcoupling structure in which a thickened charge transport layer (CTL) between the EML and the reflective electrode produces destructive interference, making the exciton-emission spectra strongly dependent on exciton position. To keep the EZ equivalent to that of the unmodified reference device, the CTL material was substituted to maintain current density-voltage (*J-V*) characteristics. Two aspects, however, remained open for broader use. First, EZ equivalence was assumed on the basis of *J-V* curve matching, supported by similar EZs in dark devices with different electron transport layer (ETL) materials and indirectly by lifetime trends; the general conditions under which it holds had yet to be clarified. Second, the EZ was parameterized as a single-peaked Gaussian for computational efficiency. While adequate for unimodal profiles, this form does not accommodate non-unimodal ones, such as U-shaped distributions arising from ambipolar charge accumulation at both EML interfaces[8].

Building on this approach, we present Single-Shot Spectral Decomposition (S3D), a generalized framework that addresses both aspects. First, S3D retains CTL thickness modulation *without* requiring CTL material substitution to match *J-V* characteristics. This is enabled by the *injection-limited EZ invariance principle*, which we identify through theory and experiments: when interfacial injection barriers are $\gtrsim$ 0.2 eV—a common condition in modern multilayer architectures[31-35]—charge dynamics are dominated by hopping across the interfaces rather than by transport through the CTL, leaving the EZ nearly unchanged even when the CTL is thickened beyond 200 nm relative to the unmodified reference device. Second, S3D stabilizes the ill-posed inversion of **Eq. (1)** through *Tikhonov regularization*, which suppresses rapidly oscillating components that experimental noise amplifies. We show that the regularized inversion yields the same EZ independent of initial values for $N(x)$ and reconstructs a range of profiles within the spatial information encoded in the measured spectrum, *without* assuming a predefined shape. S3D thus provides a single-spectrum EZ reconstruction method with defined validity conditions and quantified limits.

We test S3D in blue thermally activated delayed fluorescent (TADF) OLEDs[36] across a range of exciton distributions, tuned by varying EML cohost compositions. The reconstructed EZs show close agreement with those measured by the sensing-layer method. We then demonstrate S3D in devices spanning different emission colors, mechanisms and configurations: top-emitting, red phosphorescent, and tandem architectures, as well as narrowband multi-resonant (MR) TADF OLEDs[37] using a spectral window of only 50 nm.

## 2. Physical and Mathematical Framework

**Fig. 1a** illustrates the S3D workflow for reconstructing the EZ of a reference device. The process begins by tuning the thickness of a CTL to induce destructive interference within the EML and fabricating the corresponding OLED (Step I)[21,25-30]. The EZ of this modified device is then reconstructed by inverting **Eq. (1)** with Tikhonov regularization (Step II). Under the injection-limited EZ invariance principle (**Section 3**), the reconstructed EZ is equivalent to that of the unmodified reference device.

Discretized over wavelength and position, **Eq. (1)** takes the matrix form $\mathbf{I}_{\mathrm{EL}} = \mathbf{A}_{\mathrm{ex}}\mathbf{N}$, where $\mathbf{I}_{\mathrm{EL}} \equiv [I_{\mathrm{EL}}(\lambda_1), I_{\mathrm{EL}}(\lambda_2), \ldots, I_{\mathrm{EL}}(\lambda_m)]^{\mathrm{T}} \in \mathbb{R}^m$ is the EL spectrum sampled at $m$ discrete wavelengths. The system matrix $\mathbf{A}_{\mathrm{ex}} \equiv [\mathbf{I}_{\mathrm{ex}}(x_1), \mathbf{I}_{\mathrm{ex}}(x_2), \ldots, \mathbf{I}_{\mathrm{ex}}(x_n)] \in \mathbb{R}^{m \times n}$ contains $n$ position-dependent exciton-emission spectra, where $\mathbf{I}_{\mathrm{ex}}(x_i) \equiv [I_{\mathrm{ex}}(x_i, \lambda_1), I_{\mathrm{ex}}(x_i, \lambda_2), \ldots, I_{\mathrm{ex}}(x_i, \lambda_m)]^{\mathrm{T}} \in \mathbb{R}^m$. The vector $\mathbf{N} \equiv [N(x_1), N(x_2), \ldots, N(x_n)]^{\mathrm{T}} \in \mathbb{R}^n$ is the discretized EZ, representing the local exciton density at each position.

$\mathbf{I}_{\mathrm{ex}}(x_i)$ is the normal-direction spectrum emitted per unit exciton density at position $x_i$, modulated by the position-dependent cavity response of the OLED. It is calculated using transfer-matrix and source-term methods with measured refractive indices and layer thicknesses[38,39]. The intrinsic spectrum before the cavity modulation is taken as the photoluminescence (PL) spectrum of the freestanding EML, assuming that it is unchanged in the device (**Supplementary Fig. S1**; see **Supplementary Table S1** for comparison with the prior approach[30]). Note that S3D is valid only when $\mathbf{I}_{\mathrm{EL}}$ arises solely from the emissive states characterized by this PL spectrum; emission from other sources, such as interfacial states, the CTLs after charge or exciton leakage out of the EML, or aging-induced degradation products, would compromise reconstruction fidelity.

Given $\mathbf{I}_{\mathrm{EL}}$ and $\mathbf{A}_{\mathrm{ex}}$, the EZ can be estimated via non-negative least squares (NNLS):

$$\widehat{\mathbf{N}} = \underset{\mathbf{N} \geq 0}{\mathrm{argmin}} \|\mathbf{I}_{\mathrm{EL}} - \mathbf{A}_{\mathrm{ex}}\mathbf{N}\|_2^2 \tag{2}$$

However, when the spectral elements of $\mathbf{A}_{\mathrm{ex}}$ are similar, as is common in optically optimized OLEDs under constructive interference, the inversion is ill-conditioned and the NNLS solution becomes sensitive to experimental noise. Robust reconstruction therefore requires sufficient spectral distinguishability within $\mathbf{A}_{\mathrm{ex}}$, beyond the non-negativity constraint.

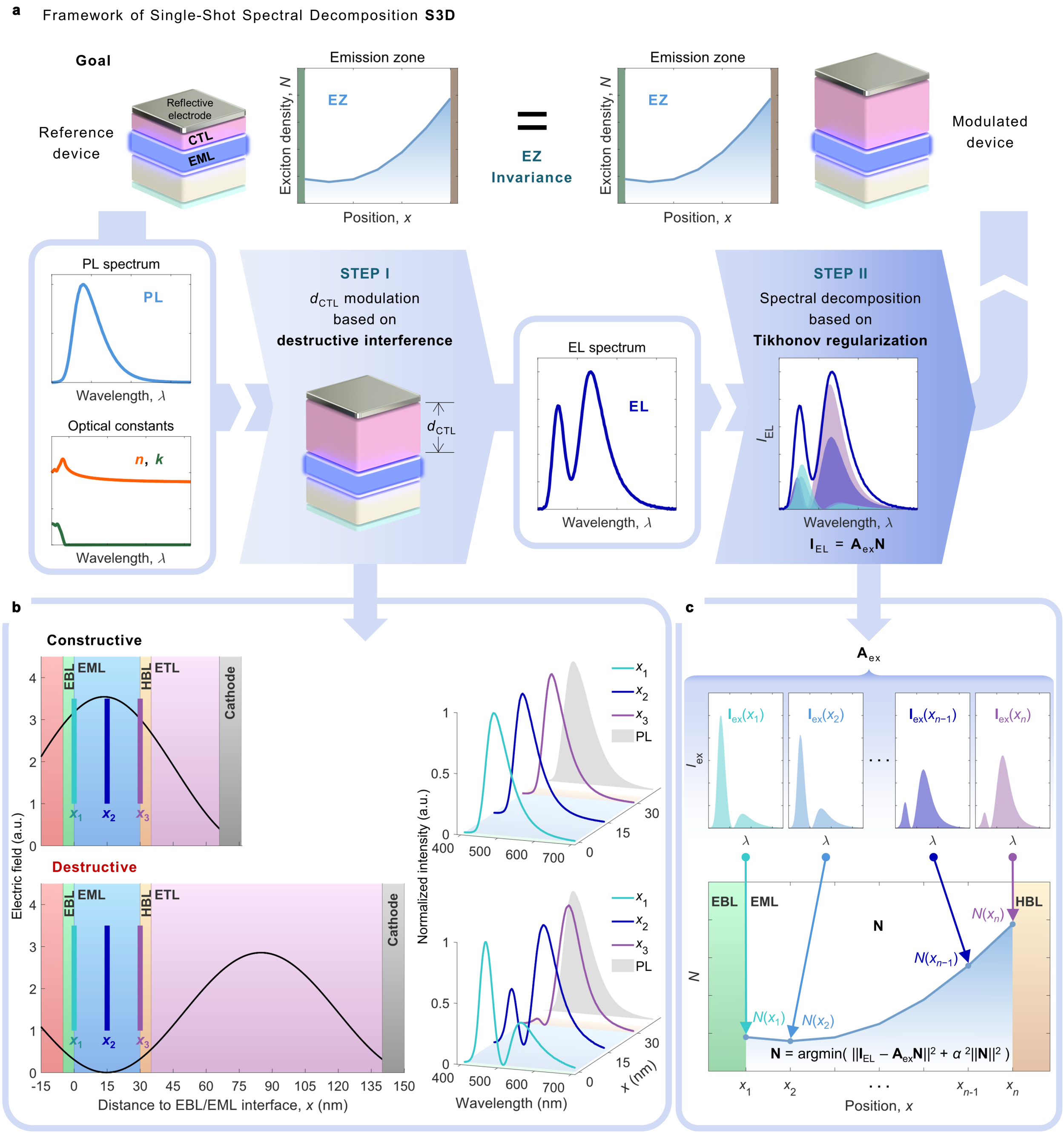

**Fig. 1 | Single-shot spectral decomposition of OLEDs.** **a**, Flowchart of the single-shot spectral decomposition (S3D) framework, composed of two operational steps: CTL thickness modulation (Step I, following Ref. 30) and Tikhonov-regularized spectral decomposition (Step II). **b**, Calculated optical electric field profiles at $\lambda = 482$ nm (Left panels) and corresponding calculated excitonic spectra ($I_{ex}$) with respect to exciton position (Right panels) for devices with constructive (Upper) and destructive (Lower) interference at the EML. The destructive interference regime exhibits enhanced spectral sensitivity to exciton position. **c**, Schematic illustration of spectral decomposition of EL spectrum ($\mathbf{I}_{EL}$) into excitonic spectra ($\mathbf{A}_{ex}$), each corresponding to the excitons located at specific positions within the EML.

S3D enhances spectral distinguishability by inducing destructive interference for normal-direction emission through CTL thickness modulation[30] (Step I, **Fig. 1b**), that is, by tuning the optical distance between the EML and the reflective electrode. The CTL corresponds to the ETL in bottom-emitting or the hole transport layer (HTL) in top-emitting architectures. **Fig. 1b** shows the electric-field-intensity profiles at $\lambda_{\text{peak}} = 482$ nm for two ETL thicknesses ($d_{\text{ETL}}$) in bottom-emitting blue TADF OLEDs (**Figs. 2a**, **2b**), chosen to approximately satisfy constructive and destructive interference conditions:

$$\Delta\phi \equiv k_{\text{ETL}} \cdot 2d_{\text{ETL}} + \pi = \begin{cases} 2m\pi & \text{constructive} \\ (2m+1)\pi & \text{destructive} \end{cases} \quad (m = 1, 2, \ldots), \tag{3}$$

where $\Delta\phi$ is the phase difference between the substrate-directed wave and the cathode-reflected wave, $k_{\text{ETL}} \equiv 2\pi n_{\text{ETL}}/\lambda_{\text{peak}}$ is the wavenumber in the ETL with refractive index $n_{\text{ETL}}$, and the $\pi$ phase shift arises from reflection at the metallic cathode. Note that **Eq. (3)** serves as a design guide; the final thickness is optimized numerically (**Methods**).

**Fig. 1b** also shows the cavity-modulated exciton-emission spectra at three representative positions: the EBL/EML interface ($x_1$), the EML center ($x_2$), and the EML/HBL interface ($x_3$) (EBL: electron blocking layer; HBL: hole blocking layer). The shaded area is the intrinsic PL spectrum of the cavity-free EML. Under constructive interference, the position-dependent spectra are nearly identical. Under destructive interference, strong spatial-to-spectral modulation produces dual-peak structures with deep inter-peak suppression at $\lambda$ = 505, 482, and 459 nm, making exciton emission from different positions spectrally distinguishable[30]. The optimization of $d_{\text{ETL}}$ to maximize spectral distinguishability is described in **Methods**.

In practice, S3D must manage two types of experimental error that affect EZ reconstruction: (i) macroscopic spectral distortions from layer thickness uncertainty, and (ii) high-spatial-frequency artifacts from random measurement noise.

Error (i) sets the lower limit of the position sampling interval $\Delta x \equiv x_{i+1} - x_i$. $\Delta x$ must be large enough that spectral differences in $\mathbf{A}_{\text{ex}}$ exceed the variation in $\mathbf{I}_{\text{EL}}$ induced by thickness uncertainty, particularly that of the CTL, which primarily governs the cavity interference. Tests of spectral distinguishability (**Methods**) indicate that $\Delta x = 5$ nm satisfies this condition for all devices investigated (**Fig. 5a–c**). Note that this 5 nm interval is the grid on which $\mathbf{N}$ is reconstructed; the spatial features recoverable on this grid are described after **Eq. (4)**.

Error (ii) is amplified because, even at $\Delta x = 5$ nm, neighboring spectra in $\mathbf{A}_{\text{ex}}$ remain highly similar, leaving the inversion in **Eq. (2)** ill-conditioned. A conventional NNLS solver then fits such perturbations in $\mathbf{I}_{\text{EL}}$[27], producing oscillatory or spiky artifacts in the reconstructed $\mathbf{N}$ that change widely with each perturbation of $\mathbf{I}_{\text{EL}}$ (**Fig. 5d**).

To suppress these noise-induced artifacts, S3D incorporates Tikhonov regularization[40] (Step II, **Fig. 1c**):

$$\widehat{\mathbf{N}} = \underset{\mathbf{N} \geq 0}{\text{argmin}} \left( \|\mathbf{I}_{\text{EL}} - \mathbf{A}_{\text{ex}}\mathbf{N}\|_2^2 + \alpha^2 \|\mathbf{N}\|_2^2 \right). \tag{4}$$

The parameter $\alpha$ suppresses rapidly oscillating components of $\mathbf{N}$ that noise amplifies most strongly. As a result, smooth variations across the EML are retained, such as shifts of the peak position, asymmetry and U-shaped distributions. The optimal $\alpha$ is chosen by L-curve analysis[40], which balances fidelity to the measured spectrum against over-smoothing (see **Methods** and **Fig. 5e**). Strongly regularized cases are shown in **Supplementary Fig. S26**. For $\alpha > 0$, the objective has a single minimum (strong convexity), enabling the reconstructed EZ to converge to the same solution independent of initial values (**Supplementary Fig. S27**).

In tests with synthetic spectra, a point-like exciton distribution is reconstructed as a smooth peak with a full width at half maximum of 3.0–7.3 nm, depending on position within the EML (**Supplementary Figs. S28a**, **b**). Cosine-modulated profiles with $k$ half-periods across the EML are recovered for $k \leq 2$ (monotonic shifts, and central or U-shaped distributions), whereas those with $k \geq 3$ (half-period $\leq$ 10 nm) are attenuated under random noise and cannot be reconstructed (**Supplementary Figs. S28c–f**). In these tests, the limits are attributable to the similarity of spectra from nearby excitons together with the smoothness imposed by regularization. Within this range, the EZ shape is not specified in advance: peaked, shifted, asymmetric, and U-shaped profiles are all recovered by the same procedure (**Supplementary Fig. S25**).

In summary, S3D estimates the EZ of an unmodified reference OLED from the reconstructed EZ of its destructive-interference counterpart. This holds under three conditions: (i) the device operates in the injection-limited regime, in which interfacial injection barriers of ~0.2 eV or higher keep the EZ nearly unchanged even when the CTL is thickened beyond 200 nm (**Sections 3.1** and **3.2**); (ii) $\mathbf{I}_{EL}$ arises solely from the emissive states in the EML characterized by its PL spectrum; and (iii) spectral differences in $\mathbf{A}_{ex}$ exceed the thickness-induced variation in $\mathbf{I}_{EL}$ at $\Delta x = 5$ nm. Under these conditions, the recoverable profiles are limited to smooth variations up to the second spatial harmonic ($k \leq 2$).

# 3. Results and Discussion

## 3.1. EZ vs. CTL thickness

To validate the underlying principle of S3D—EZ invariance under CTL thickness modulation—we fabricated bottom-emitting blue TADF OLEDs in which the ETL or HTL thickness was varied systematically while the materials were kept identical.

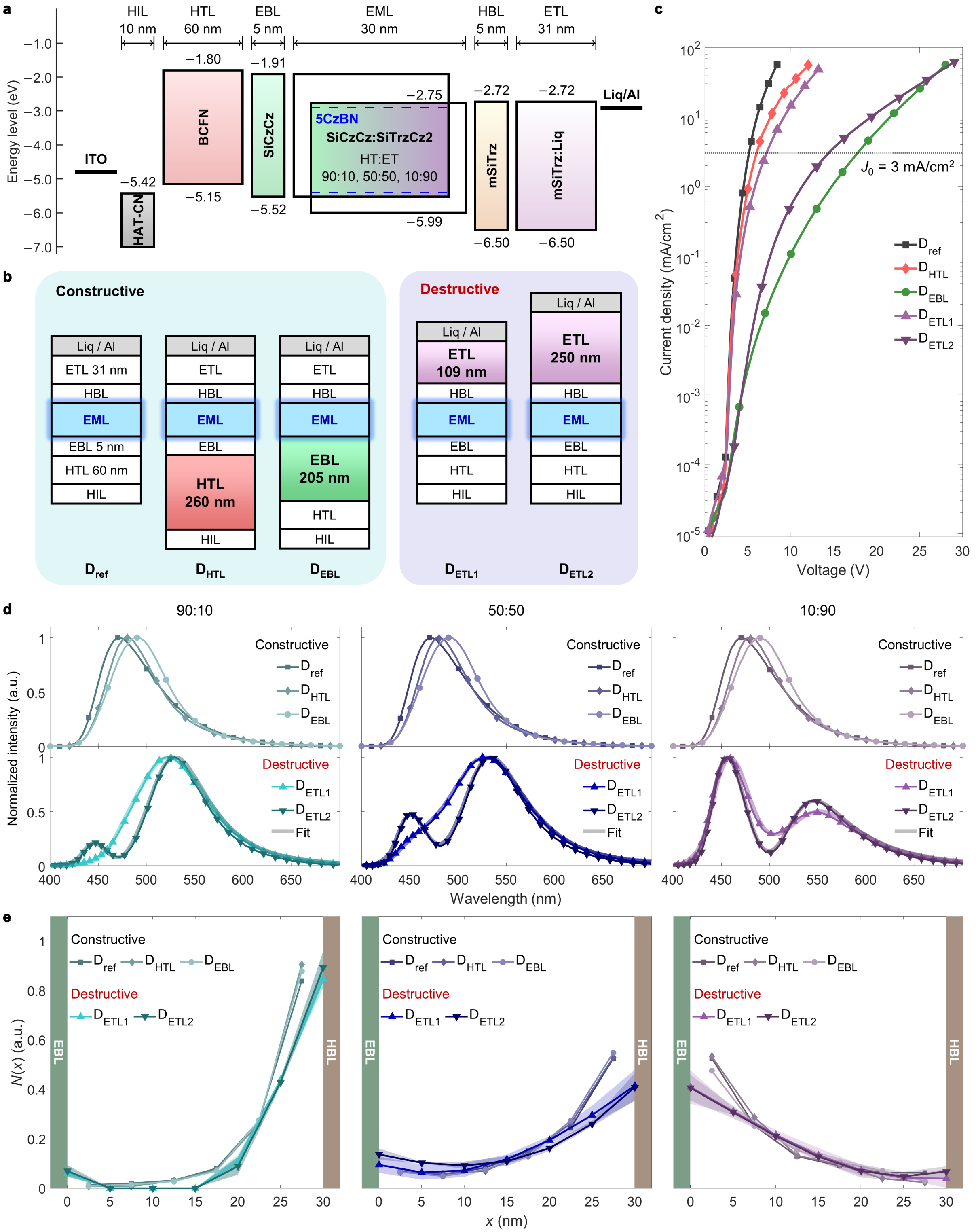

**Fig. 2 | EZs in CTL-thickness-modulated OLEDs.** **a**, Diagram of the device structure and energy levels. All devices ($D_{ref}$, $D_{HTL}$, $D_{EBL}$ and $D_{ETL1,2}$) share identical materials. **b**, Device configurations of $D_{ref}$, $D_{HTL}$, $D_{EBL}$ and $D_{ETL1,2}$, highlighting the variations in CTL thicknesses. **c**, *J-V* characteristics of devices. **d**, EL spectra of (Upper) the constructive devices ($D_{ref}$, $D_{HTL}$, and $D_{EBL}$) and (Lower) the destructive interference devices ($D_{ETL1,2}$) with distinct cohost ratios of 90:10, 50:50, and 10:90. Filled curves in the lower panels represent the reconstructed (fitted) spectra via optical decomposition. **e**, EZs for $D_{ref}$, $D_{HTL}$, $D_{EBL}$, and $D_{ETL1,2}$ with cohost ratios of 90:10, 50:50, and 10:90. EZs for $D_{ref}$, $D_{HTL}$, and $D_{EBL}$ were extracted using the sensing-layer method, whereas those for $D_{ETL1,2}$ were obtained using S3D. Shaded regions represent the standard deviation across three independent measurements for $D_{ETL1,2}$.

The reference device ($D_{ref}$), optimized for maximum outcoupling and low operating voltage, had the following structure[41] (**Fig. 2a**): 150 nm indium tin oxide (ITO) as an anode / 10 nm 1,4,5,8,9,11-hexaazatriphenylenehexacarbonitrile (HAT-CN) hole injection layer (HIL) / 60 nm *N*-([1,1′-Biphenyl]-4-yl)-9,9-dimethyl-*N*-(4-(9-phenyl-9H-carbazol-3-yl)phenyl)-9H-fluoren-2-amine (BCFN) HTL / 5 nm 9-(3-(triphenylsilyl)phenyl)-9H-3,9′-bicarbazole (SiCzCz) EBL / 30 nm EML / 5 nm 2-Phenyl-4,6-bis(3-(triphenylsilyl)phenyl)-1,3,5-triazine (mSiTrz) HBL / 31 nm mSiTrz doped with 8-hydroxyquinolinolato-lithium (Liq, 50 wt%) as the ETL / 1.5 nm Liq electron injection layer (EIL) / 100 nm-thick aluminum (Al) cathode.

The EML consisted of a blue TADF emitter 2,3,4,5,6-penta(carbazol-9-yl)benzonitrile (5CzBN)[36] doped at 15 wt% into a cohost system of a hole transporting (HT) host (SiCzCz) and an electron transporting (ET) host (9,9′-(6-(3-(triphenylsilyl)phenyl)-1,3,5-triazine-2,4-diyl)bis(9H-carbazole); SiTrzCz2). Three HT:ET host ratios (90:10, 50:50, and 10:90 wt%) were used to generate diverse EZ profiles.

For EZ reconstruction via S3D (**Eq. (4)**), two destructive-interference devices, $D_{ETL1}$ and $D_{ETL2}$, were prepared with ETL thicknesses of 109 nm ($m = 1$ in **Eq. (3)**) and 250 nm ($m = 2$). At these thicknesses, the spectral dip described in **Section 2** (**Fig. 1b**) lies within the main emission band and shifts with exciton position ($x$), making the basis spectra in $\mathbf{A}_{ex}$ from different EML positions distinguishable[30] (**Fig. 5a**).

These spectra depend primarily on $d_{ETL}$, which sets the distance between the EML and the cathode. $\mathbf{A}_{ex}$ was therefore calculated using the $d_{ETL}$ measured for each device-fabrication batch (**Methods**), which accounts for run-to-run thickness deviations. The *within-batch* deviation (±1 nm) is small enough for exciton emission spectra at neighboring positions ($\Delta x = 5$ nm) to remain distinguishable (**Methods**).

The EZs reconstructed by S3D were validated against those measured by the sensing-layer method, which serves as the experimental benchmark[10,22,23]. However, this method cannot be applied directly to the destructive-interference devices ($D_{ETL1}$ and $D_{ETL2}$), because their strong position-dependent spectral distortion prevents the accurate separation of the probe signal from the intrinsic emission of the EML (**Supplementary Fig. S2**). We therefore fabricated two additional devices, $D_{HTL}$ and $D_{EBL}$, in which the HTL and EBL were thickened by 200 nm to match the total device thickness of $D_{ETL2}$. Because these layers lie between the EML and the semi-transparent ITO anode, the EML-cathode distance is unchanged and the cavity remains constructive, compatible with sensing-layer measurements. At the same time, the *J-V* curve shifts are as large as those of the destructive-interference devices. This design allows a direct test of EZ invariance under CTL thickness variation and associated shifts in driving voltage. In total, fifteen device configurations were investigated: five architectures ($D_{ref}$, $D_{HTL}$, and $D_{EBL}$ analyzed by the sensing-layer method; $D_{ETL1}$ and $D_{ETL2}$ by S3D) at three cohost ratios (90:10, 50:50, and 10:90 wt%).

**Fig. 2c** shows the *J-V* characteristics of all five architectures with the representative 50:50 cohost ratio, which differ markedly. At a current density of $J_0 = 3$ mA/cm$^2$, the operating voltage of $D_{EBL}$ (17.7 V) is more than three times that of $D_{ref}$ (5.1 V; **Supplementary Fig. S3** for device efficiencies). **Fig. 2d** shows the EL spectra at $J_0$ for constructive-interference (top row) and destructive-interference devices (bottom row) at the three cohost ratios. The constructive-interference spectra are largely insensitive to cohost ratio, whereas the destructive-interference spectra exhibit pronounced variations. This is because the cohost ratio changes the exciton distribution, which sets the weights of the strongly position-dependent exciton-emission spectra ($\mathbf{A}_{ex}$) that compose the EL spectrum (**Eq. (1)**). The EZs ($\mathbf{N}$) reconstructed by S3D through regularized inversion (**Eq. (4)**; **Fig. 2e**) yield EL spectra ($\mathbf{A}_{ex}\mathbf{N}$, shaded curves) that closely reproduce the measured $\mathbf{I}_{EL}$ (solid lines with symbols) at all cohost ratios (**Supplementary Fig. S4** and **Table S2** for regularization details).

**Fig. 2e** compares the S3D-reconstructed EZs of $D_{ETL1}$ and $D_{ETL2}$ with the sensing-layer EZs of $D_{ref}$, $D_{HTL}$, and $D_{EBL}$ at $J_0$ (**Supplementary Fig. S5**). The two methods agree at all cohost ratios. Importantly, the EZs are nearly identical across all five architectures, whichever charge-transport layer was thickened (ETL, HTL, or EBL) and despite large differences in *J-V* characteristics (**Fig. 2c**). This demonstrates EZ invariance under CTL thickness modulation without material change in these devices. EZs at other current densities are provided in **Supplementary Fig. S6**.

The minor remaining differences between the S3D and sensing-layer EZs may partly arise from the perturbative nature of the sensing layer: even at sub-nanometer thickness, the probe dopant can act as a charge trap (**Supplementary Fig. S7** and **Table S3**) and harvest excitons over ~5 nm via energy transfer, broadening the measured profiles[8]. In addition, to obtain the EZ for each cohost ratio, the sensing-layer method required six devices, one for each of the six exciton positions at 5 nm intervals ($x$ = 2.5, 7.5, …, 27.5 nm). In contrast, S3D requires a single thickness-modulated device per cohost ratio, reconstructing the EZ at the same 5 nm spacing.

EZ invariance was also observed in green phosphorescent OLEDs with HTL thicknesses from 50 to 200 nm (**Supplementary Fig. S8**). Together with the blue TADF results, this indicates that, in the devices tested, the EZ at a given current density remains largely insensitive to CTL thickness. In contrast, **Supplementary Fig. S9** shows that a device whose *J-V* characteristics were matched to $D_{ref}$ by CTL material substitution has a different EZ. In these devices, CTL thickness can therefore serve as an independent degree of freedom that modulates the emission spectrum without perturbing the exciton distribution, enabling EZ reconstruction by S3D. The conditions under which this invariance holds are examined in **Section 3.2**.

## 3.2. Physical Origin of EZ Invariance

While **Section 3.1** demonstrates S3D in devices that exhibit EZ invariance under CTL thickness modulation, its applicability to other devices depends on when this invariance holds. We therefore examine the physical determinants of the EZ.

The EZ is the spatial distribution of excitons that decay radiatively. After formation by electron-hole recombination, the exciton profile can be reshaped by diffusion, quenching, and annihilation, but the EZ is largely set by the spatial distributions of electrons and holes. These distributions are determined by the steady-state balance of charge injection and transport (**Supplementary Figs. S10**, **S11** and **Tables S4**, **S5**). We describe both processes by Miller-Abrahams hopping[42,43]:

$$w_{ij} = w_0 \exp\left(-\frac{\Delta + |\Delta|}{2k_{\mathrm{B}}T}\right), \tag{5}$$

where $w_{ij}$ is the hopping rate from molecular site $i$ to $j$, $\Delta \equiv E_j - E_i$ is their energy difference, $w_0$ is the attempt frequency, $k_{\mathrm{B}}$ is the Boltzmann constant, and $T$ is the temperature. Given that the charge transit time is the inverse of the hopping rate ($t_0 \equiv 1/w_0$), we define two timescales: the transport time $\tau_{\mathrm{tr}}$ for a charge to cross a transport layer, and the injection time $\tau_{\mathrm{inj}}$ to surmount a heterointerface barrier $\Delta$. $\tau_{\mathrm{tr}}$ scales linearly with layer thickness $d$ and inversely with mobility $\mu$ ($\tau_{\mathrm{tr}} \propto d/\mu$), whereas $\tau_{\mathrm{inj}}$ scales exponentially with barrier height ($\tau_{\mathrm{inj}} \propto \exp(\Delta/k_{\mathrm{B}}T)$). For example, a barrier of 0.2 eV at the interface between two materials increases $\tau_{\mathrm{inj}}$ by about three orders of magnitude, which can exceed $\tau_{\mathrm{tr}}$ across a layer.

For the blue TADF OLED studied, **Fig. 3a** illustrates the transport times across the BCFN HTL ($\tau_{\mathrm{HTL}}$) and SiCzCz EBL ($\tau_{\mathrm{EBL}}$) and the injection time at the HTL/EBL interface ($\tau_{\mathrm{HTL/EBL}}$) with $\Delta = 0.37$ eV. Here, $\Delta$ corresponds to the highest occupied molecular orbital (HOMO) offset between the BCFN HTL and SiCzCz EBL[41]. **Fig. 3b** compares $\tau_{\mathrm{HTL}}$, $\tau_{\mathrm{EBL}}$, and $\tau_{\mathrm{HTL/EBL}}$, along with their sum at $T = 300$ K for $\mathrm{D_{ref}}$, $\mathrm{D_{HTL}}$, and $\mathrm{D_{EBL}}$. $\tau_{\mathrm{HTL/EBL}} \sim 1.6 \times 10^6\, t_0$ exceeds the transport times $\tau_{\mathrm{HTL}}$ and $\tau_{\mathrm{EBL}}$ by two to four orders of magnitude in all devices, indicating that hole transport is injection-limited.

Consequently, increasing the HTL thickness four-fold in $\mathrm{D_{HTL}}$ or the EBL thickness forty-fold in $\mathrm{D_{EBL}}$, with the corresponding rise in transport time, hardly affects the overall charge dynamics and leaves the EZ unchanged relative to $\mathrm{D_{ref}}$ (**Fig. 2e**). The EZs of $\mathrm{D_{HTL}}$ and $\mathrm{D_{EBL}}$ are also nearly identical despite an order-of-magnitude difference in hole mobility between the HTL and EBL ($\mu_{\mathrm{HTL}} = 3.4 \times 10^{-5}$ $\mathrm{cm^2/V \cdot s}$ vs. $\mu_{\mathrm{EBL}} = 3.5 \times 10^{-6}$ $\mathrm{cm^2/V \cdot s}$; **Supplementary Fig. S12**, **Table S6**). Transport across the bulk layer thus has a marginal influence on the EZ *in the presence of* an injection barrier.

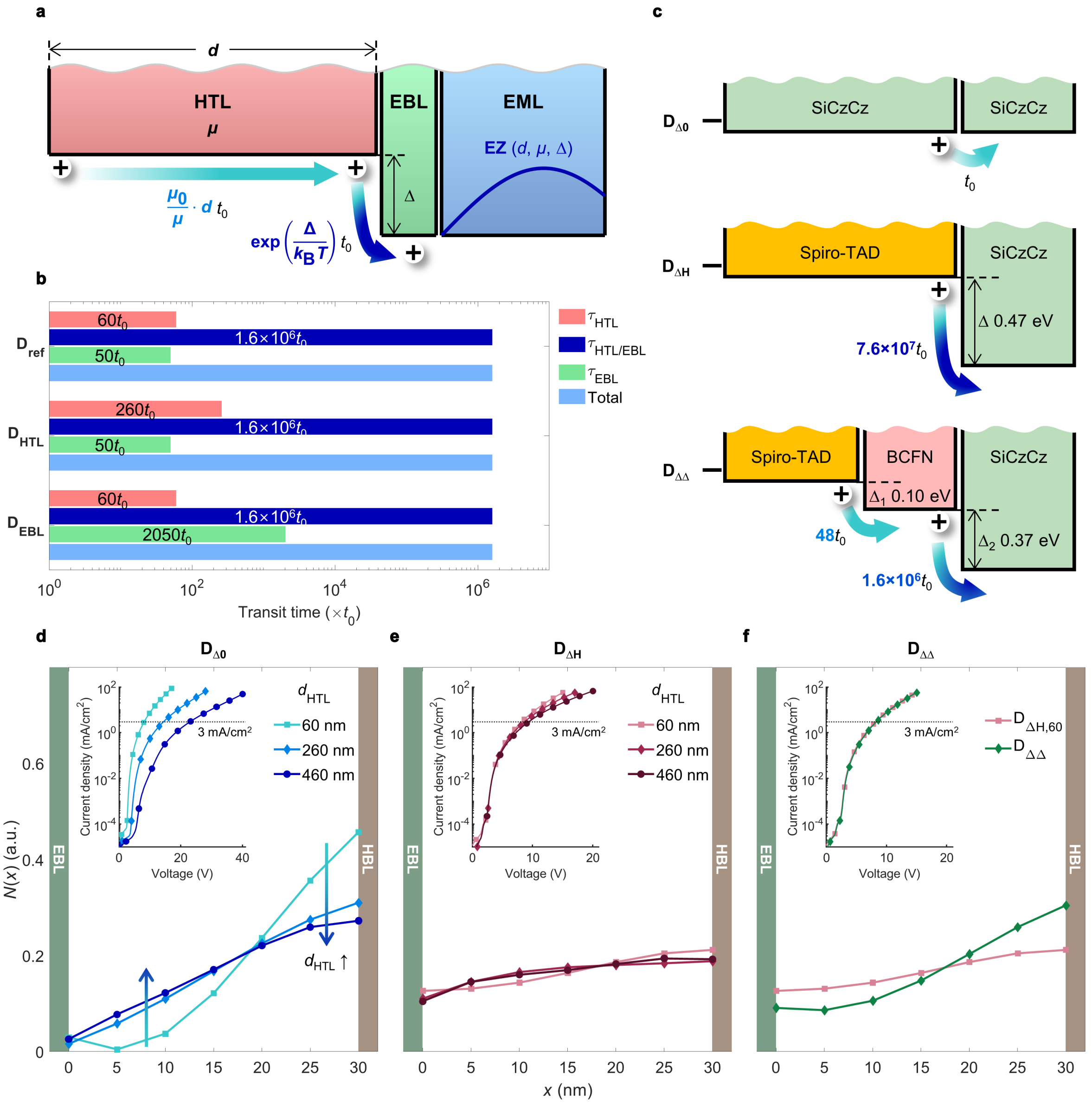

**Fig. 3 | Physical determinants of the EZ. a**, Schematic illustration of hole transport and the resulting EZ in OLEDs. **b**, Calculated transit time of holes in $D_{ref}$, $D_{HTL}$, and $D_{EBL}$. **c**, Schematic illustration of device architectures with varied interface energy offsets: $D_{\Delta 0}$, $D_{\Delta H}$, and $D_{\Delta\Delta}$. **d–f**, EZs of (**d**) $D_{\Delta 0}$, (**e**) $D_{\Delta H}$, and (**f**) $D_{\Delta\Delta}$ (cohost ratio 50:50). For (**d**) $D_{\Delta 0}$ and (**e**) $D_{\Delta H}$, the HTL thickness is varied to 60, 260, and 460 nm, while in **f**, the EZs of $D_{\Delta H}$ and $D_{\Delta\Delta}$ are compared at a fixed HTL thickness of 60 nm. Insets in the top-left corners of **d–f** display the corresponding *J-V* characteristics. All EZs in **d–f** were obtained using the proposed S3D method.

To test the role of the interfacial barrier in determining the EZ, we designed three devices ($D_{\Delta 0}$, $D_{\Delta H}$, and $D_{\Delta\Delta}$) with different HTL/EBL interface configurations (**Fig. 3c**). $D_{\Delta 0}$ removes the barrier ($\Delta = 0$ eV) by replacing the BCFN HTL with SiCzCz. The HAT-CN HIL was also replaced by $MoO_3$-doped SiCzCz (15 wt%) to provide near-Ohmic hole injection from the anode into this modified HTL (**Supplementary Fig. S13**). $D_{\Delta H}$ raises the barrier to $\Delta = 0.47$ eV by replacing the BCFN HTL with 2,2′,7,7′-tetrakis(*N*,*N*-diphenylamino)-9,9-spirobifluorene (Spiro-TAD). In both devices, HTL thickness was varied ($d_{HTL}$ = 60, 260, and 460 nm) to compare the effect of transport time *with and without* a barrier. $D_{\Delta\Delta}$ uses a stacked HTL (50 nm Spiro-TAD / 10 nm BCFN) that creates cascaded barriers: $\Delta_1 = 0.10$ eV at the Spiro-TAD/BCFN interface[14] and $\Delta_2 = 0.37$ eV at the BCFN/SiCzCz interface. Compared with the single-barrier device $D_{\Delta H}$ with $d_{HTL} = 60$ nm (denoted as $D_{\Delta H,60}$), $D_{\Delta\Delta}$ has the same total HTL thickness ($50 + 10 = 60$ nm) and barrier sum ($\Delta_1 + \Delta_2 = 0.47$ eV), but an intermediate energy step provided by the BCFN layer between the Spiro-TAD HTL and SiCzCz EBL. All interface-modified devices use a 50:50 cohost ratio (detailed device structures in **Supplementary Table S7**).

**Figs. 3d–f** show the S3D-reconstructed EZs for $D_{\Delta 0}$, $D_{\Delta H}$, and $D_{\Delta\Delta}$ at $J_0 = 3$ mA/cm$^2$, with *J-V* characteristics in the insets (EL spectra used for reconstruction in **Supplementary Fig. S14** and **Table S8**). Without a barrier ($D_{\Delta 0}$), the EZ shifts gradually as $d_{HTL}$ increases from 60 to 460 nm: exciton accumulation increases at the EBL/EML interface and decreases at the EML/HBL interface (**Fig. 3d**). This suggests that transport time affects the EZ when *no* interfacial barrier is present. With a barrier ($D_{\Delta H}$, $\Delta = 0.47$ eV), however, the EZ remains nearly invariant even under the same ~eight-fold increase in $d_{HTL}$ (**Fig. 3e**).

The comparison between $D_{\Delta H,60}$ and $D_{\Delta\Delta}$ (**Fig. 3f**) suggests that the exponential dependence of injection time governs the EZ. Despite nearly *identical J-V* characteristics, the two devices have different EZs: $D_{\Delta\Delta}$ shows a higher exciton density at the EML/HBL interface, indicating deeper hole penetration into the EML. This is attributed to the cascaded barriers in $D_{\Delta\Delta}$, which shortens the effective injection time from $\propto \exp((\Delta_1+\Delta_2)/k_BT)$ in $D_{\Delta H}$ to $\propto \exp(\Delta_1/k_BT) + \exp(\Delta_2/k_BT)$, a ~50-fold reduction (**Fig. 3c** and **Supplementary Fig. S15**).

Overall, these results indicate that EZ invariance holds when charge injection, rather than transport, limits the charge dynamics (the injection-limited regime). This occurs when interfacial barriers are $\gtrsim 0.2$ eV (**Supplementary Fig. S16**), a common situation in modern multilayer OLEDs[31-35]. The EZ then remains nearly invariant because the transport time stays well below the injection time. In this regime, the EZ does not track the *J-V* characteristics: thickening a CTL shifts the driving voltage without altering the EZ (**Fig. 2c,e**), whereas devices with nearly identical *J-V* characteristics can have different EZs (**Fig. 3f** and **Supplementary Fig. S9**). In the devices tested, *J-V* curve matching by CTL material substitution[30] is therefore neither required nor indicative of EZ preservation.

## 3.3. Broad Application of S3D

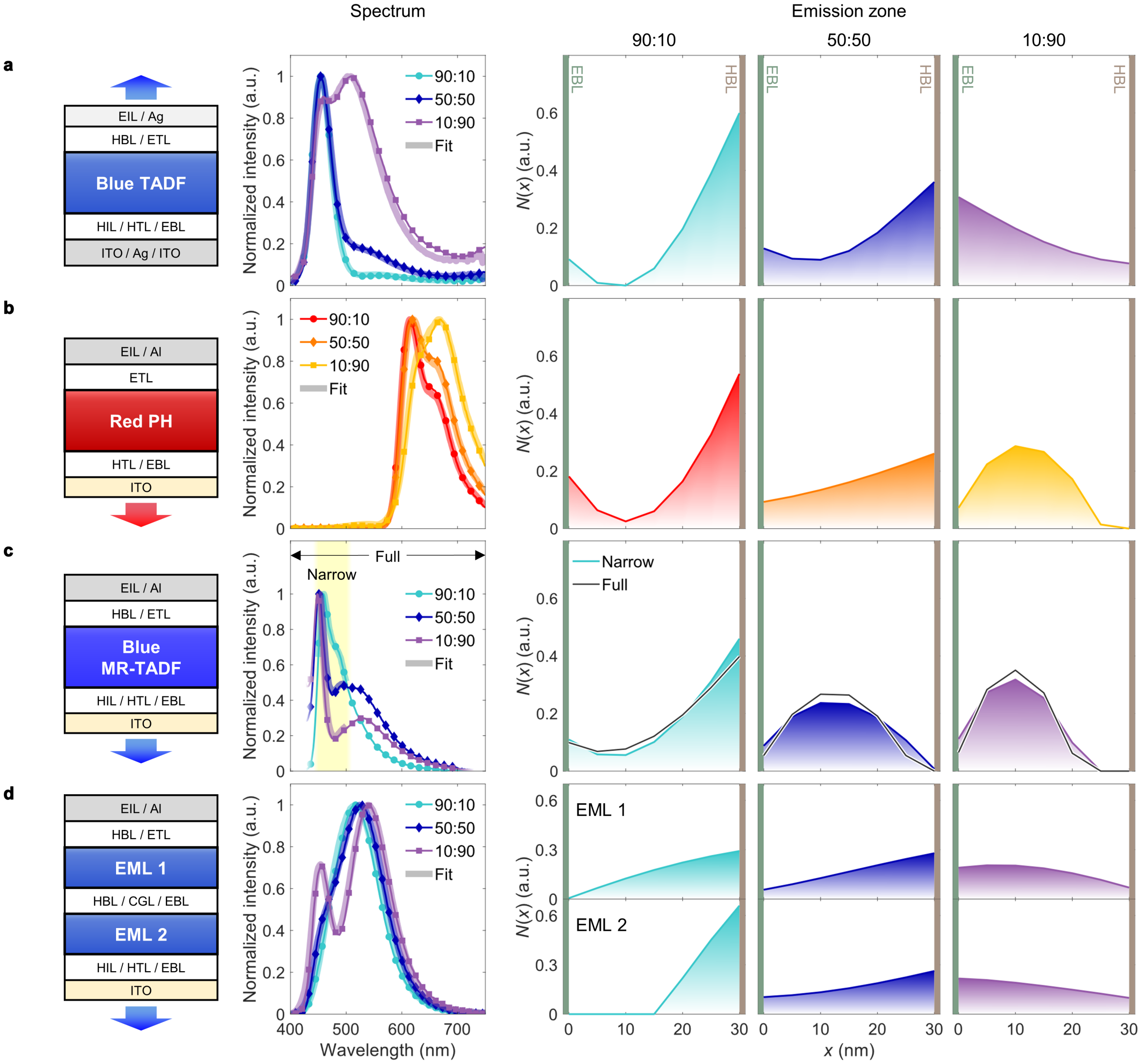

**Fig. 4 | EZ reconstruction across diverse OLED architectures.** EZ mapping of (**a**) blue TADF top-emitting, (**b**) red phosphorescent, (**c**) blue MR-TADF and (**d**) blue two-stacked OLEDs with varying cohost ratios of 90:10, 50:50, and 10:90. Left panels: Experimental EL spectra (solid lines with symbols) for devices under destructive interference within EML, overlaid with reconstructed spectra (shaded curves) via S3D. Right panels: Extracted EZ profiles of each architecture. In **c**, for the MR-TADF OLED, the EZs extracted using a limited wavelength window of 450–500 nm (colored lines) are compared with those derived from the full emission spectrum (black lines). All EZs were obtained using the proposed S3D framework.

The practical value of S3D lies in its ability to reconstruct EZs across diverse OLED architectures, spanning emission colors, emission mechanisms, and device configurations. To demonstrate this, we fabricated four representative systems: a *top-emitting* blue TADF OLED using the broadband emitter 5CzBN (full width at half maximum, FWHM = 90 nm; **Fig. 4a**), a bottom-emitting *red phosphorescent* OLED using $Ir(mphmq)_2(tmd)$ (**Fig. 4b**), a bottom-emitting blue TADF OLED employing the *narrowband MR-TADF emitter* DABNA-1[37] (FWHM = 27 nm; **Fig. 4c**), and a bottom-emitting *tandem* OLED composed of two stacked 5CzBN-TADF units (**Fig. 4d**) [DABNA-1: 5,9-diphenyl-5,9-diaza-13b-boranaphtho[3,2,1-de]anthracene; $Ir(mphmq)_2(tmd)$: bis[2-(3,5-dimethylphenyl)-4-methyl-quinoline](acetylacetonate)iridium(III)]. Each architecture was prepared with three HT:ET cohost ratios (90:10, 50:50, and 10:90) (see **Supplementary Figs. S17–S20** and **Table S9** for details).

**Fig. 4** shows the EZs for all four architectures reconstructed by S3D on the 5 nm grid. All devices exhibit a consistent trend: the EZ shifts toward the EML/HBL interface at a 90:10 cohost ratio, toward the EBL/EML interface at 10:90, and is broadly distributed at 50:50.

Several of these architectures (red phosphorescent, top-emitting and tandem OLEDs) make EZ mapping with the sensing-layer method[10,22,23] difficult. It requires infrared sensing dopants for red OLEDs, but efficient ones are scarce because non-radiative losses grow as the energy gap narrows[44,45]. In top-emitting structures, strong microcavity effects spectrally distort the sensing signal (**Supplementary Fig. S21**). In tandem devices, the number of required fabrications scales linearly with the number of emissive units. Angle- and polarization-resolved spectral decomposition[21,27,28] avoids sensing layers and is applicable in principle, but requires more complex measurements and careful optical alignment. Single-spectrum reconstruction[30] avoids both burdens by tuning the cavity through CTL thickness modulation, which makes a single normal-direction spectrum sufficient. S3D builds on this approach by identifying the condition under which the modulation leaves the EZ nearly unchanged, making additional *J-V* curve matching by CTL material substitution unnecessary in the injection-limited regime.

To assess S3D under limited spectral information, as encountered in narrowband emitters, we reconstructed the EZ of the MR-TADF OLED (DABNA-1) using only the 450–500 nm spectral window. As shown in **Fig. 4c**, the result closely matches the EZ obtained from the full 400–750 nm window. This indicates that S3D works even under spectral constraints.

## 4. Conclusion and outlook

S3D extends single-spectrum EZ reconstruction by identifying the injection-limited EZ invariance principle: when interfacial barriers are $\gtrsim 0.2$ eV, the EZ is governed by interfacial injection rather than by bulk transport, allowing CTL thickness to serve as an optical degree of freedom for cavity modulation without material substitution to match *J-V* characteristics. Combined with Tikhonov-regularized inversion, S3D reconstructs EZ profiles on a 5 nm reconstruction grid without assuming a predefined shape. It was cross-validated against the sensing-layer method in blue TADF OLEDs and demonstrated in top-emitting, red phosphorescent, tandem and narrowband MR-TADF OLEDs. Validity further requires EL arising solely from the EML emissive states, and the recoverable profiles are limited to smooth variations up to the second spatial harmonic ($k \leq 2$).

The reconstruction within a 50 nm spectral window suggests extension to narrowband emitting systems, including phosphor-sensitized or TADF-sensitized fluorescent OLEDs[46,47], and to QD[48] and perovskite LEDs[49], for which optical feasibility was previously examined by simulation[30]; whether invariance holds in these systems remains to be tested.

## 5. Methods

***Device fabrication and characterization*** | All OLEDs were fabricated by vacuum thermal evaporation at a base pressure of $\sim 1 \times 10^{-7}$ Torr. $J$-$V$ and external quantum efficiency (EQE)-$J$ characteristics were measured using a two-channel source measure unit (Keithley 2604b) and a calibrated photodiode (Thorlabs FDS1010-CAL). EL spectra of devices and PL spectra of standalone EML films were recorded with a fiber-coupled calibrated spectrometer (Ocean Optics FLAME-T-VIS-NIR). For PL measurements, the standalone EML films were excited at 325 nm using a HeCd continuous-wave laser (Kimmon). For each fabrication batch, the CTL was also deposited onto a Si witness substrate positioned adjacent to the OLED samples and exposed to the evaporation flux only during CTL deposition. Its thickness, measured by spectroscopic ellipsometry (Ellipso Technology Elli-SEUN), was used in the optical model to compute batch-specific exciton-emission spectra ($\mathbf{A}_{\mathrm{ex}}$) for EZ reconstruction. Within a batch, thickness variations across the deposition area were quantified as $\sigma \leq 0.25$ nm ($4\sigma = 1.0$ nm, $\approx 99.99\%$ confidence level; **Supplementary Fig. S22** and **Table S10**; see also **Table S1** for comparison with the prior approach[30]). Batch-specific $\mathbf{A}_{\mathrm{ex}}$ account for run-to-run differences in $d_{\mathrm{ETL}}$: for example, three separate $\mathrm{D}_{\mathrm{ETL2}}$ batches measured $d_{\mathrm{ETL}} = 245 \pm 1$, $249 \pm 1$ and $250 \pm 1$ nm, and in each case the device EML remained in the destructive-interference regime, where exciton-emission spectra from different EML positions are distinguishable above the thickness-uncertainty threshold (**Fig. 5a**).

***Distinguishability test*** | The spatial sampling interval $\Delta x = x_{i+1} - x_i$ must be large enough that spectral differences among exciton-emission spectra ($\mathbf{A}_{\mathrm{ex}}$) exceed those induced by CTL thickness uncertainty, which primarily governs $\mathbf{A}_{\mathrm{ex}}$; otherwise, the reconstruction would reflect thickness-induced artifacts rather than position-dependent spectral variations. To quantify this distinguishability, we define the spectral residual $r_i$ that remains when each $\mathbf{I}_{\mathrm{ex}}(x_i)$ is fitted using the remaining basis spectra:

$$r_i \equiv \frac{\min\limits_{\mathbf{c}_{\backslash i}} \|\mathbf{I}_{\mathrm{ex}}(x_i) - \mathbf{A}_{\mathrm{ex},\backslash i} \mathbf{c}_{\backslash i}\|_2}{\|\mathbf{I}_{\mathrm{ex}}(x_i)\|_2}, \tag{6}$$

where $\mathbf{A}_{\mathrm{ex},\backslash i} \in \mathbb{R}^{m \times (n-1)}$ is the subset of $\mathbf{A}_{\mathrm{ex}}$ excluding the $i$-th column and $\mathbf{c}_{\backslash i} \in \mathbb{R}^{n-1}$ is the corresponding coefficient vector. A larger residual $r_i$ indicates greater spectral distinguishability of $\mathbf{I}_{\mathrm{ex}}(x_i)$ from the remaining spectra ($\mathbf{A}_{\mathrm{ex},\backslash i}$).

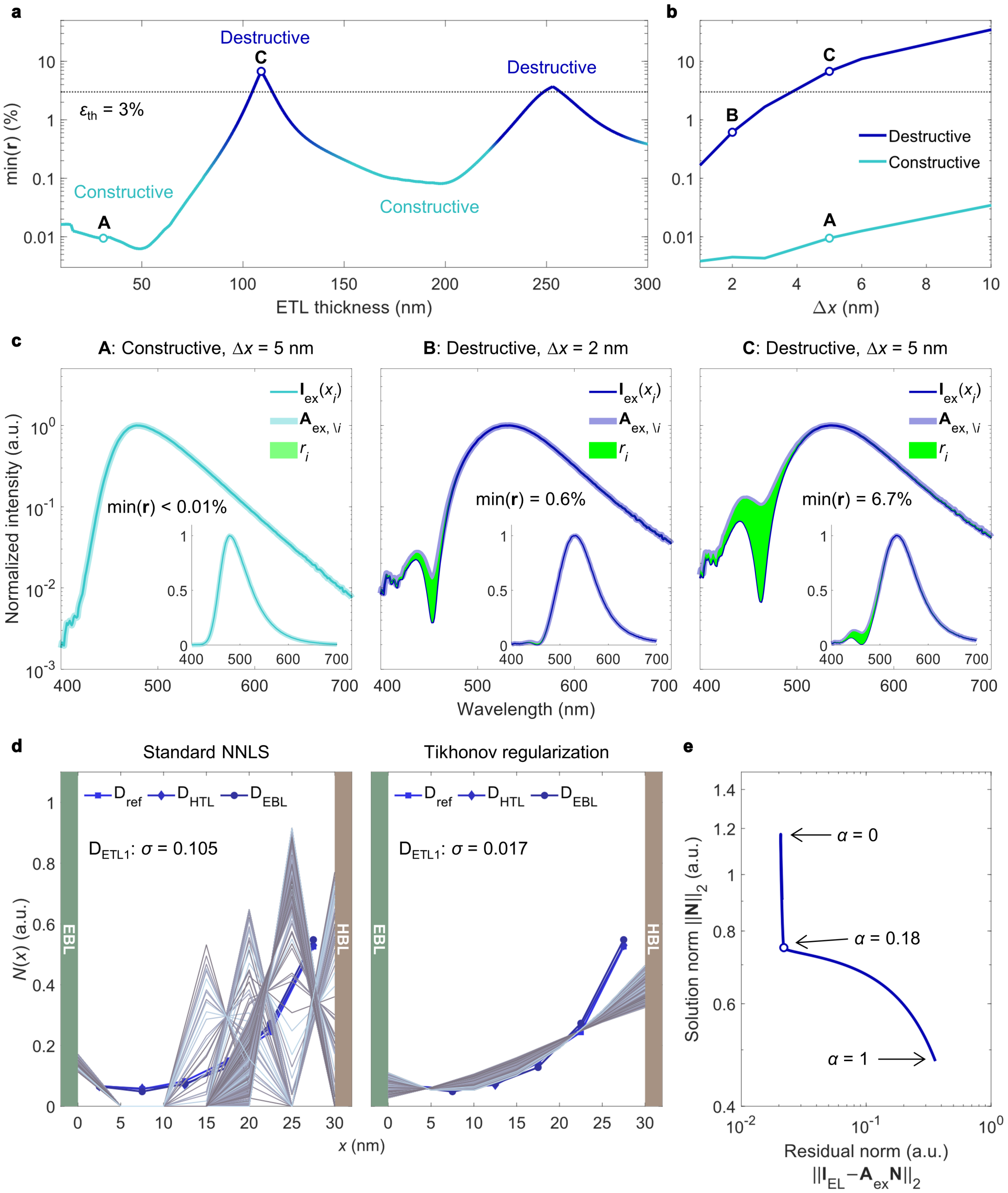

**Fig. 5 | Distinguishability and stability of S3D. a**, Minimum residual error min($\mathbf{r}$) as a function of ETL thickness for 5CzBN with $\Delta x$ = 5 nm, demonstrating the transition between constructive and destructive interference regimes and its impact on spectral distinguishability. **b**, min($\mathbf{r}(\Delta x)$) versus spatial interval $\Delta x$ for 5CzBN. The minimum grid spacing ($\Delta x_{min}$) is defined as the point where min($\mathbf{r}(\Delta x)$) exceeds the experimental error threshold $\varepsilon_{th}$. **c,** Spectral distinguishability tests for 5CzBN showing the least distinguishable basis spectrum ($r_i$ = min($\mathbf{r}$)) under: constructive interference with a spatial interval of $\Delta x$ = 5 nm; destructive interference with $\Delta x$ = 2 nm; and destructive interference with $\Delta x$ = 5 nm. The main y-axes in each figure are plotted on a logarithmic scale, while the corresponding insets in the lower-right corners display spectra on a linear scale. **d**, Overlapped EZ profiles for $D_{ETL1}$ (cohost ratio 50:50) reconstructed over 500 iterations with random wavelength shifts (up to ±2.5 nm) artificially introduced to the measured EL spectrum, obtained via two distinct numerical algorithms: standard NNLS and Tikhonov regularization. For comparative cross-validation, the EZs for $D_{ref}$, $D_{HTL}$, and $D_{EBL}$ extracted using the sensing-layer method are also displayed. **e**, L-curve analysis for Tikhonov regularization, showing the trade-off between the residual norm and the solution norm used to determine the regularization parameter $\alpha$.

Reducing $\Delta x$ improves nominal spatial granularity of EZ but increases spectral similarity within $\mathbf{A}_{\mathrm{ex}}$, thereby reducing $r_i$. The minimum grid spacing ($\Delta x_{\min}$) is therefore defined as the smallest interval for which all residuals $\mathbf{r} \equiv [r_1, r_2, \ldots, r_n]$ exceed the error threshold:

$$\Delta x_{\min} \equiv \min\{\Delta x | \min(\mathbf{r}(\Delta x)) \geq \varepsilon_{\mathrm{th}}\}, \tag{7}$$

where $\varepsilon_{\mathrm{th}} = 3\%$ is the upper bound of spectral variation induced by CTL thickness uncertainty. Optical simulations show that a ±1 nm CTL thickness deviation, the $4\sigma$ bound of within-batch thickness variations ($\sigma \leq 0.25$ nm), distorts the spectra by less than 3% at all emitting positions for CTL thicknesses of 100–300 nm (**Supplementary Figs. S22**, **S23** and **Table S10**).

**Fig. 5a** shows $\min(\mathbf{r})$ as a function of $d_{\mathrm{ETL}}$ at $\Delta x = 5$ nm for the blue TADF OLED. $\mathrm{D}_{\mathrm{ref}}$ ($d_{\mathrm{ETL}} = 31$ nm, constructive interference) yields $\min(\mathbf{r}) < 0.01\% \ll \varepsilon_{\mathrm{th}}$, indicating $\mathbf{A}_{\mathrm{ex}}$ remains spectrally *indistinguishable*. In contrast, $\min(\mathbf{r})$ peaks at 6.7% for $\mathrm{D}_{\mathrm{ETL1}}$ ($d_{\mathrm{ETL}} = 109$ nm) and 3.7% for $\mathrm{D}_{\mathrm{ETL2}}$ ($d_{\mathrm{ETL}} = 250$ nm), both above $\varepsilon_{\mathrm{th}}$. At these thicknesses, destructive interference between the substrate-directed and cathode-reflected components of exciton emission produces a spectral dip within the main emission band, which shifts in wavelength with exciton position ($x$)—or the exciton-cathode distance.

**Fig. 5b** shows the dependence of $\min(\mathbf{r})$ on $\Delta x$. Under constructive interference, $\min(\mathbf{r})$ remains below $\varepsilon_{\mathrm{th}}$ at all $\Delta x$ examined, indicating that this cavity condition does not provide sufficient distinguishability for S3D. By contrast, under destructive interference, $\min(\mathbf{r})$ exceeds $\varepsilon_{\mathrm{th}}$ at $\Delta x \gtrsim 4$ nm, indicating that $\Delta x = 5$ nm is a feasible reconstruction grid. **Fig. 5c** shows the *least* distinguishable exciton-emission spectrum $\mathbf{I}_{\mathrm{ex}}(x_i)$—yielding $r_i = \min(\mathbf{r})$—for three representative cases: $\mathrm{D}_{\mathrm{ref}}$ at $\Delta x = 5$ nm (Case A), $\mathrm{D}_{\mathrm{ETL1}}$ at $\Delta x = 2$ nm (Case B) and $\mathrm{D}_{\mathrm{ETL1}}$ at $\Delta x = 5$ nm (Case C), with their corresponding $r_i$ marked in **Fig. 5a** and **Fig. 5b**. While Case C maintains $\min(\mathbf{r}) = 6.7\% > \varepsilon_{\mathrm{th}}$, Cases A (<0.01%) and B (0.6%) fall below $\varepsilon_{\mathrm{th}}$. Thus, the criterion in **Eq. (7)** requires both a destructive-interference cavity and a sufficiently large $\Delta x$. Reconstruction at finer grids ($\Delta x < 5$ nm) is examined in **Supplementary Fig. S24**, which shows lower fidelity at finer intervals.

***Tikhonov regularization*** | Even at $\Delta x = 5$ nm, the strong spectral correlation in $\mathbf{A}_{\mathrm{ex}}$ leaves the inversion of **Eq. (2)** ill-conditioned and susceptible to small perturbations of $\mathbf{I}_{\mathrm{EL}}$, such as measurement noise. To evaluate this sensitivity, we performed a Monte Carlo robustness test (**Fig. 5d**) in which random wavelength shifts (500 iterations, up to ±2.5 nm) were applied to the measured $\mathbf{I}_{\mathrm{EL}}$ of $\mathrm{D}_{\mathrm{ETL1}}$ (HT:ET = 50:50), mimicking shifts in spectral peaks and minima that could arise from layer-thickness uncertainty or instrumental error. Under standard NNLS, such perturbations are amplified into high-spatial-frequency oscillations, with a profile-to-profile standard deviation of $\sigma = 0.105$. Restricting $\mathbf{N}$ to a predefined functional form (e.g., Gaussian[21,28,30]) also avoids such artifacts but cannot represent EZs that deviate from the assumed shape, such as a U-shaped distribution (**Supplementary Fig. S25** and **Table S11**).

Tikhonov regularization addresses this by penalizing high-spatial-frequency components in $\mathbf{N}$ without forcing it to conform to a specific geometric shape. Under identical perturbations, the regularized inversion reduces the profile-to-profile standard deviation to $\sigma = 0.017$ (**Fig. 5d**). The regularization parameter $\alpha$ (**Eq. (4)**) is selected from the L-curve (**Fig. 5e**), which plots the residual norm ($\|\mathbf{I}_{\mathrm{EL}} - \mathbf{A}_{\mathrm{ex}}\mathbf{N}\|_2$) against the solution norm ($\|\mathbf{N}\|_2$) over $0 \le \alpha \le 1$. Its optimal value $\alpha_{\mathrm{opt}}$ is identified at the L-curve corner by minimizing the Euclidean distance from the origin in log-log scale:

$$\alpha_{\mathrm{opt}} \equiv \underset{\alpha}{\mathrm{argmin}}[(\log\|\mathbf{I}_{\mathrm{EL}} - \mathbf{A}_{\mathrm{ex}}\mathbf{N}\|_2)^2 + (\log\|\mathbf{N}\|_2)^2] \tag{8}$$

where $\mathbf{N}$ is the solution of **Eq. (4)** at a given $\alpha$. In the under-regularized regime ($\alpha < \alpha_{\mathrm{opt}}$), noise overfitting produces oscillatory artifacts; in the over-regularized regime ($\alpha > \alpha_{\mathrm{opt}}$), excessive smoothing broadens the profile and degrades fit quality (**Supplementary Fig. S26**). $\alpha_{\mathrm{opt}}$ (0.18 for $D_{\mathrm{ETL1}}$; see **Supplementary Tables S2**, **S9** for other devices) thus balances fidelity to $\mathbf{I}_{\mathrm{EL}}$ against suppression of oscillations. Moreover, the inversion yields nearly the same EZ independent of initial values (**Supplementary Fig. S27**) and does not require a predefined shape (**Supplementary Fig. S25**).

***Spatial resolution and resolvable features*** | $\Delta x = 5$ nm, determined from the distinguishability test (**Eq. (7)**), is the grid on which the EZ is calculated. The spatial EZ features recoverable on this grid were examined with synthetic spectra using $D_{\mathrm{ETL1}}$ in two tests.

(i) Broadening of sharp features: Spectra were generated from delta-function profiles at $x = 0, 5, ..., 30$ nm and inverted by Tikhonov regularization. The reconstructed peaks had FWHMs of 3.0–7.3 nm, depending on position (**Supplementary Figs. S28a, b**).

(ii) Spatial-frequency content: Cosine-modulated EZ profiles,

$$N_{\mathrm{cos}}(x) \equiv 0.5 + 0.15 \cos\left(\frac{k\pi x}{L}\right), \tag{9}$$

were used, where $L = 30$ nm is the EML thickness and $k = 1–4$ is the number of half-periods across the EML (**Supplementary Figs. S28c–f**). Synthetic spectra $\mathbf{I}_{\mathrm{EL}} = \mathbf{A}_{\mathrm{ex}}\mathbf{N}_{\mathrm{cos}}$ were corrupted with 1% Gaussian noise and inverted by Tikhonov regularization. Profiles with $k = 1$ (monotonic shifts) and with $k = 2$ (central or U-shaped distributions) were recovered, whereas those with $k \ge 3$ (half-period $\le 10$ nm) were attenuated and cannot be reconstructed.

## Acknowledgments

**Funding:** This work was supported by the National Research Foundation of Korea (NRF) grant funded by the Korean government (MSIT) (Grant No. RS-2025-00515710), the Korea Planning & Evaluation Institute of Industrial Technology (KEIT) grant funded by the Korean government (MOTIR) (RS-2025-25452683) and the BK21 FOUR program of the Education and Research Program for Future ICT Pioneers, Seoul National University, in 2026.

**Author contributions:** J.J., K.Y., and I.W. contributed equally. J.J. and K.Y. designed the experiments and fabricated and characterized OLEDs. K.Y. developed optical and electrical simulations. J.J. and I.W. developed the mathematical model. All authors discussed the results, and wrote and edited the manuscript. J.L. planned and supervised this project.

# Supplementary Information for

# “Physics and applications of single-shot emission zone reconstruction in organic light-emitting diodes”

Jinwon Jun[1*], Kwangmo Yang[1*], Ingyu Woo[1*], and Jaesang Lee[1†]

[1]Department of Electrical and Computer Engineering, Inter-University Semiconductor Research Center, Seoul National University, Seoul 08826, Republic of Korea

[†]Corresponding author: jsanglee@snu.ac.kr

[*]These authors contributed equally.

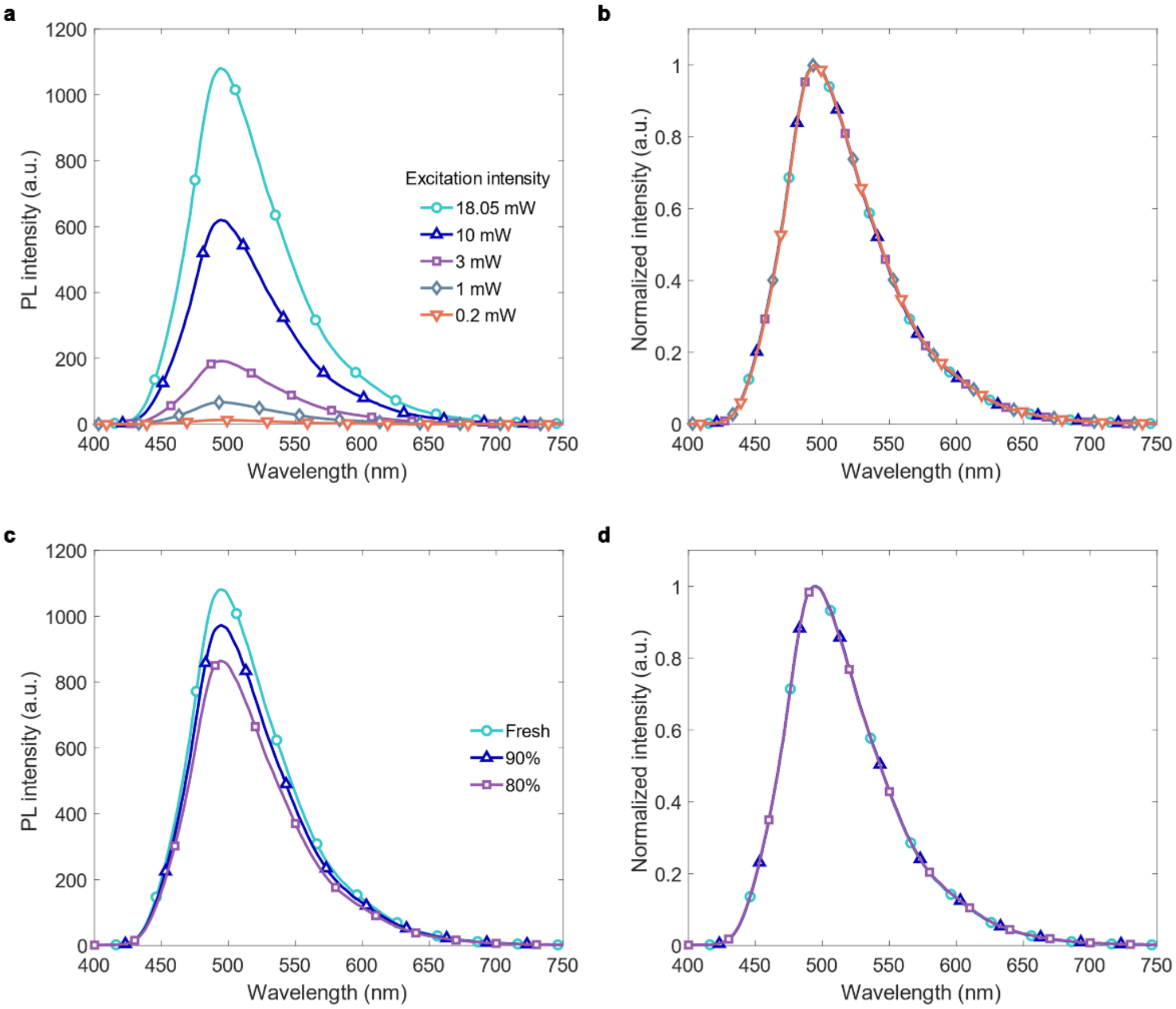

**Fig. S1 | Invariance of the intrinsic PL spectrum.** PL spectra of a 5CzBN-based EML film (cohost ratio 50:50) under 325 nm excitation: (**a**) raw and (**b**) normalized PL spectra measured across varying excitation intensities; (**c**) raw and (**d**) normalized PL spectra comparing fresh and photo-degraded states (degraded to 90% and 80% of initial PL intensity) induced by laser exposure. Spectral invariance under varying excitation densities (corresponding approximately to the exciton-density range generated under electrical operation at $J$ = 0.5–50 $mA/cm^2$) and degradation conditions supports the assumption that the intrinsic emission spectrum remains constant across current density variations or operational aging.

| Optical input | Aspect | S3D (this work) | Ref. 30 [a] |
|---|---|---|---|
| Intrinsic emission spectrum | Measurement sample | Freestanding EML film on a substrate | Optically optimized ("bright") OLED with the same EML |
| | Procedure | Direct PL measurement | Bright-device EL spectrum divided by the simulated cavity modulation |
| | Simulation input | None | An arbitrary (e.g., constant) EZ; effect on the extracted spectrum reported as small, with iterative refinement possible once the EZ is known |
| | $J$-dependence | Single PL spectrum, taken as unchanged in the device (**Supplementary Fig. S1**) | Spectrum may change slightly with $J$; measured at each relevant $J$ |
| | Key assumption | PL of the freestanding EML represents the intrinsic EML emission under EL operation (no parasitic emission outside the EML) | Intrinsic spectra identical between bright and dark devices (same EML, matched $J$-$V$, comparable EZs) |
| CTL / microcavity thickness | Measurement sample | A CTL film deposited on a Si witness substrate placed adjacent to the OLED samples | Thin-EML (6 nm) dark OLED, one of four quarters of the same substrate |
| | Procedure | Spectroscopic ellipsometry, for each batch | Fitting of the 6 nm-EML device emission spectrum to optical simulation (Setfos), with the anode-source distance, source-cathode distance, and EML width as unknowns |
| | Key assumption | Within-batch thickness uniformity between witness substrate and OLED samples<br>($\sigma \leq 0.25$ nm, $4\sigma = 1.0$ nm; **Supplementary Fig. S22**, **Table S10**) | Constant EZ across the 6 nm EML (by exciton diffusion); EML-cathode thickness uniform within the substrate (<1 nm) |

[a] Mac Ciarnáin *et al.* (*Adv. Mater.* 34, 2201409, 2022)

**Table S1 | Comparison of optical-input characterization procedures in S3D and Ref. 30.**

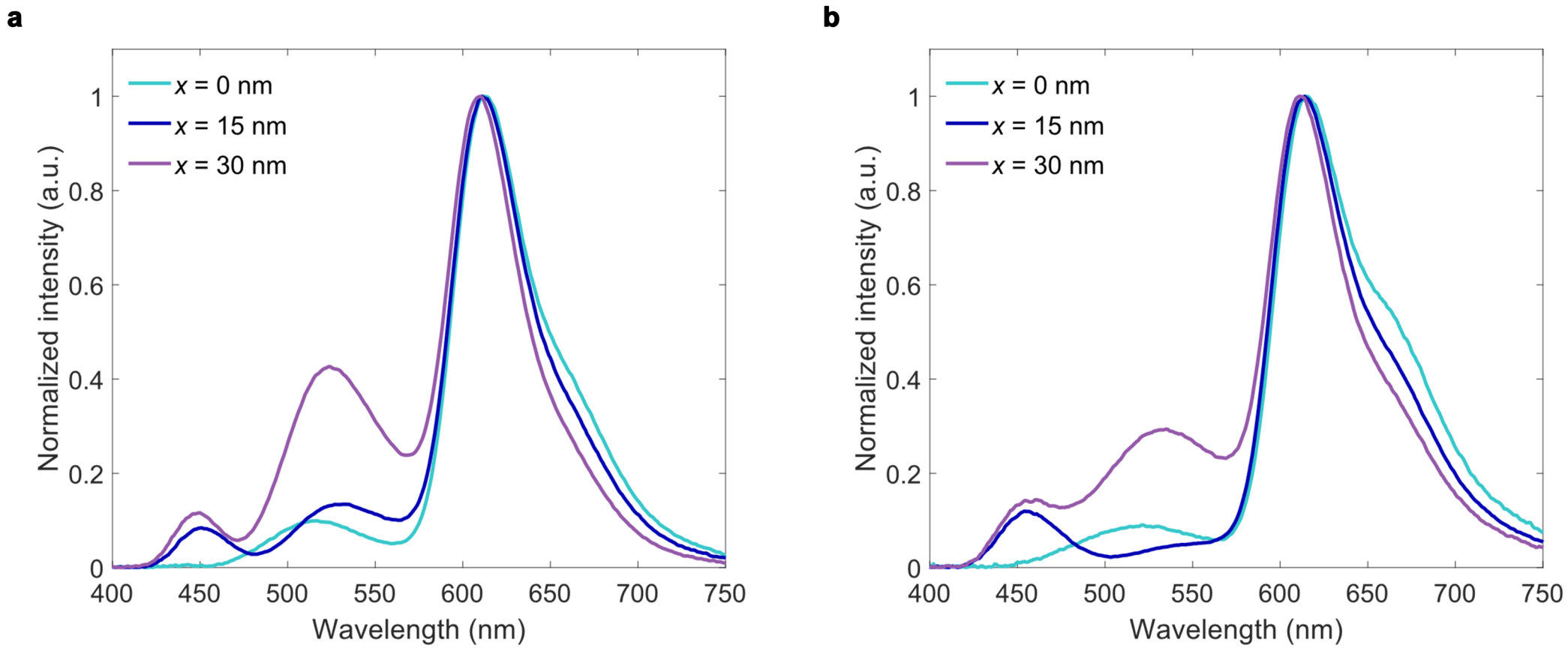

**Fig. S2 | EL spectra of $D_{ETL}$ devices with a sensing layer.** EL spectrum of (**a**) $D_{ETL1}$ and (**b**) $D_{ETL2}$ with a sensing layer ($Ir(MDQ)_2(acac)$, 0.5 nm) inserted at $x$ = 0 nm (EBL/EML interface), 15 nm (center of EML) and 30 nm (EML/HBL interface) (HT:ET ratio = 50:50, measured at $J_0$ = 3 $mA/cm^2$). Depending on the position at which the sensing layer is inserted, not only the red emission but also the blue emission undergoes significant changes in both spectral shape and intensity. This makes it difficult to separate the blue and red emissions, which prevents application of the sensing-layer method to $D_{ETL}$.

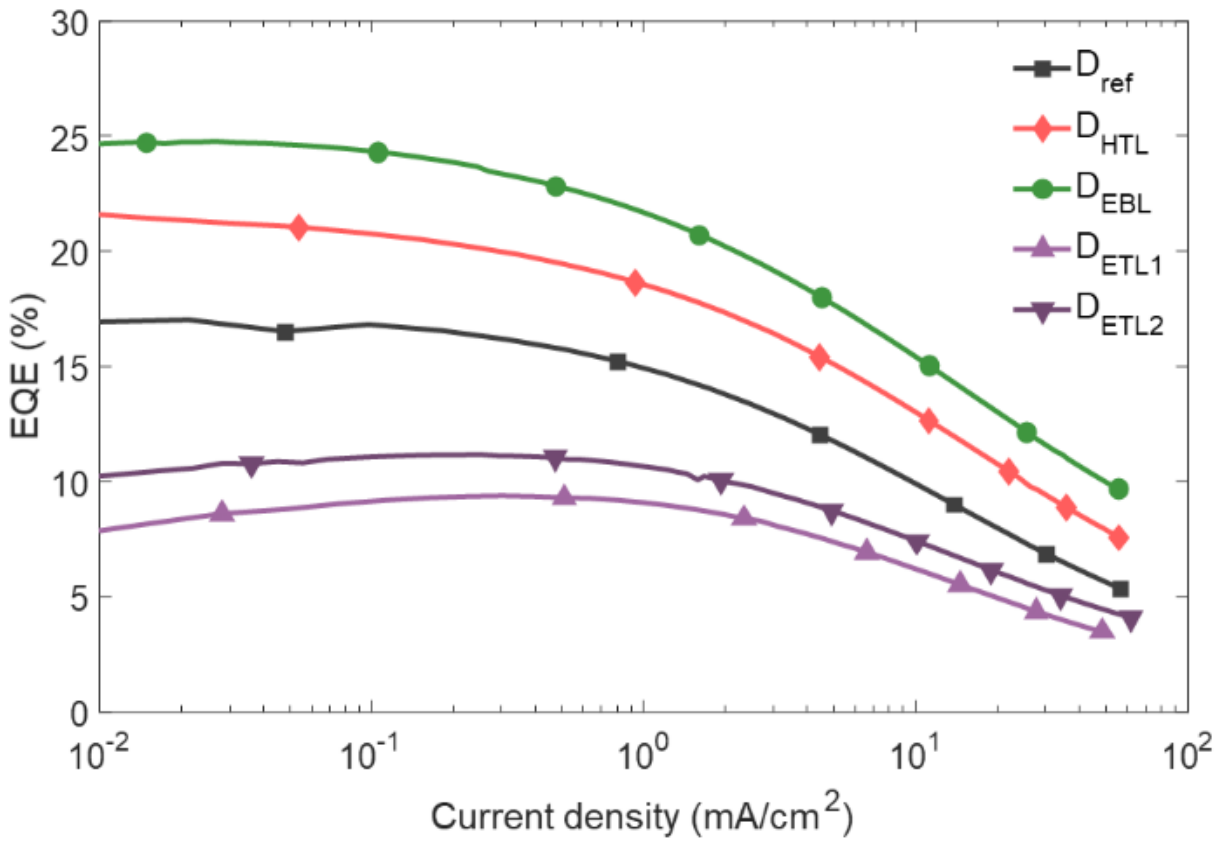

**Fig. S3 | EQE-*J* of CTL-thickness-modulated OLEDs.** External quantum efficiencies (EQEs) for $D_{ref}$, $D_{HTL}$, $D_{EBL}$, $D_{ETL1}$, and $D_{ETL2}$ (HT:ET ratio = 50:50). Devices with constructive interference ($D_{ref}$, $D_{HTL}$, and $D_{EBL}$) exhibit relatively higher EQEs of ~20%, whereas those with destructive interference ($D_{ETL1}$ and $D_{ETL2}$) show lower EQEs of ~10%. These variations reflect the strong impact of the microcavity interference conditions on the optical outcoupling efficiency of each architecture.

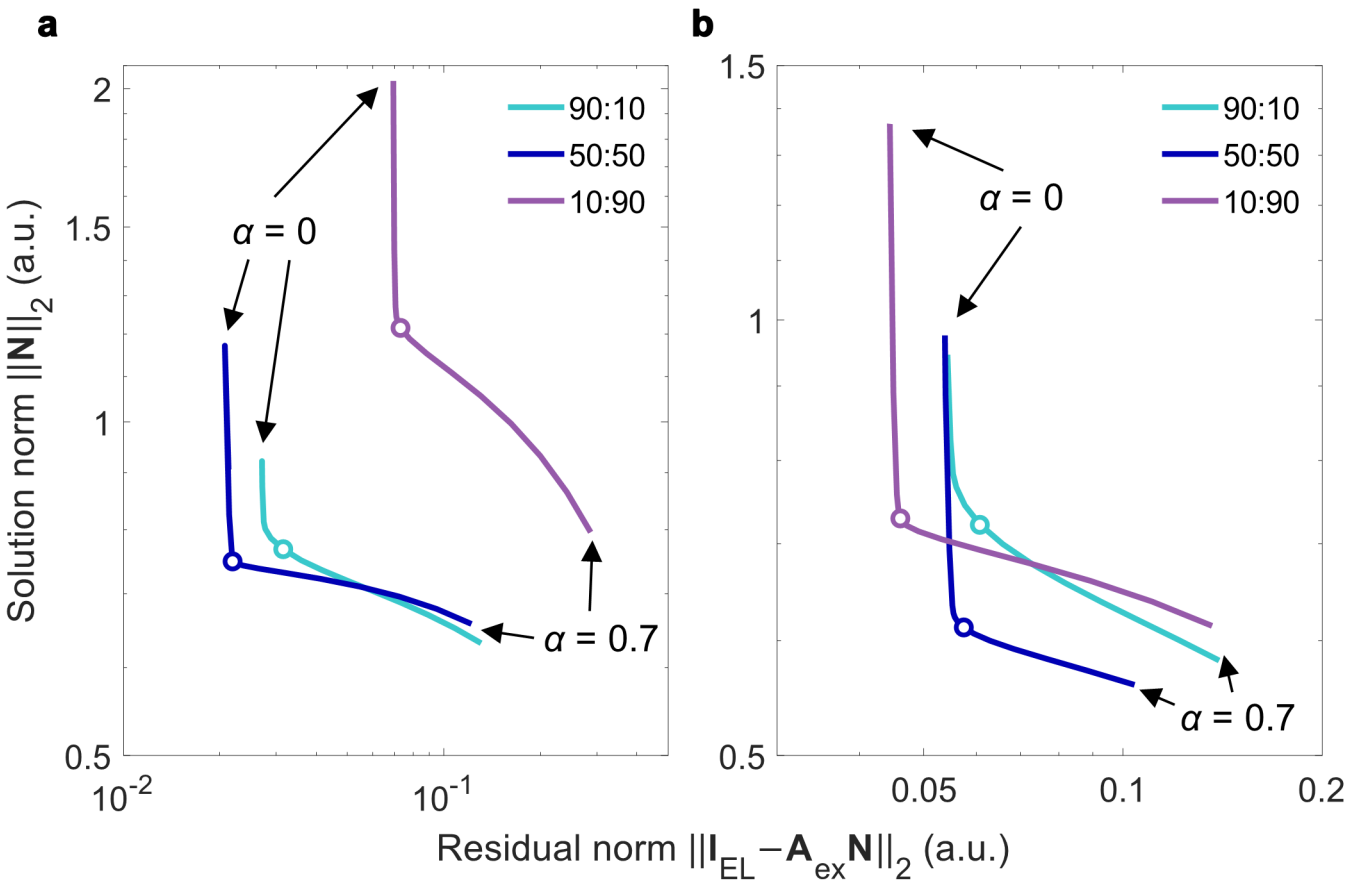

**Fig. S4 | L-curves for Fig. 2.** L-curves obtained via Tikhonov regularization for the spectral decomposition of (**a**) $D_{ETL1}$ and (**b**) $D_{ETL2}$ corresponding to **Fig. 2**.

| Device | $D_{ETL1}$ | | | $D_{ETL2}$ | | |
| --- | --- | --- | --- | --- | --- | --- |
| Host ratio, HT:ET | 90:10 | 50:50 | 10:90 | 90:10 | 50:50 | 10:90 |
| Optimal $\alpha$ | 0.28 | 0.18 | 0.31 | 0.37 | 0.38 | 0.29 |
| Residual norm [a]<br>$\Vert\mathbf{I}_{EL} - \mathbf{A}_{ex}\mathbf{N}\Vert_2$ | 0.032 | 0.022 | 0.073 | 0.061 | 0.057 | 0.046 |

[a] $\mathbf{I}_{EL}$ is normalized ($||\mathbf{I}_{EL}||_2 = 1$).

**Table S2 | Optimal $\alpha$ and residual norms for Fig. 2.**

**Fig. S4** presents the complete Tikhonov regularization trajectories (L-curves) for $D_{ETL1}$ and $D_{ETL2}$ corresponding to **Fig. 2**, with their quantified optimal regularization parameters ($\alpha_{opt}$) and corresponding residual norms summarized in **Table S2**.

A critical observation from these trajectories is the behavior of the residual norm at $\alpha = 0$, which represents the standard unregularized NNLS inversion. Specifically, for $D_{ETL1}$ with HT:ET = 10:90, the absolute baseline residual norm ($||\mathbf{I}_{EL} - \mathbf{A}_{ex}\mathbf{N}||_2$) at $\alpha = 0$ stands at 7.3%, exceeding the 3% threshold ($\varepsilon_{th}$). Because $\alpha = 0$ imposes no regularization penalty, this unregularized residual error defines the baseline error floor between the measured and reconstructed spectra, attributable to experimental measurement noise and physical stack variations. Consequently, a residual norm above $\varepsilon_{th}$ at $\alpha_{opt}$ reflects this inherent baseline discrepancy rather than a numerical artifact introduced by over-smoothing.

In real-world multilayer architectures, these physical uncertainties inherently deviate from an idealized, perfectly stratified optical forward model. These variances include:

1. thickness uncertainties across any of the constituent layers within the multilayer stack, extending beyond the specific target CTL modulated between the EML and the reflective electrode.
2. subtle variations in the emissive dipole orientation factors under different host-guest blend configurations.

3. batch-to-batch variations in the wavelength-dependent optical constants ($n$, $k$).

Crucially, as shown in **Fig. S4**, the transition from the unregularized state ($\alpha = 0$) to the mathematically optimized corner ($\alpha_{\text{opt}}$) stabilizes the solution vector norm by suppressing high-frequency numerical oscillations while introducing negligible increase to this baseline spectral residual. This indicates that the reconstruction remains within the range of experimental uncertainty, with the baseline spectral residual set by measurement noise and stack variations.

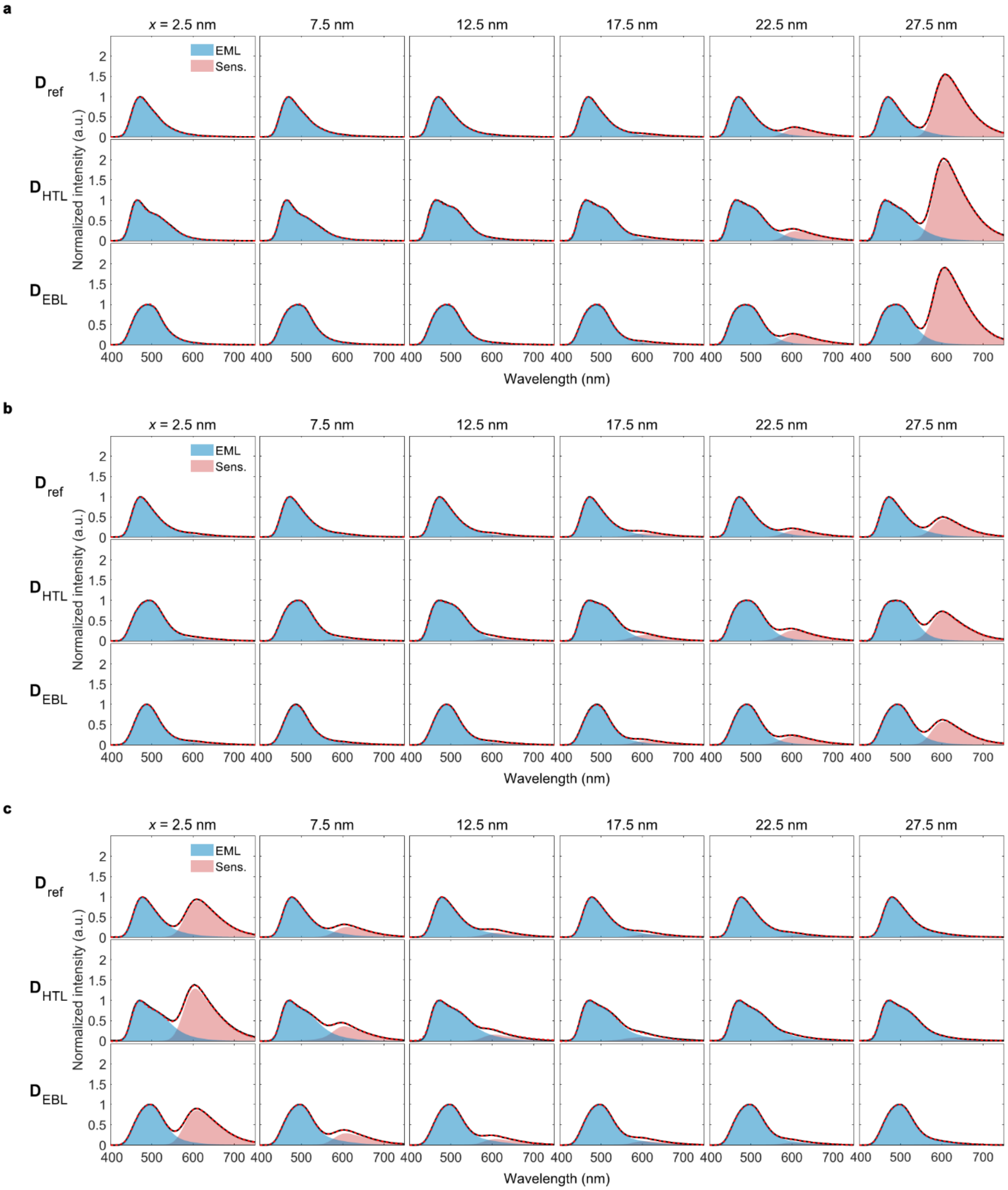

**Fig. S5 | Sensing-layer methods for $D_{ref}$, $D_{HTL}$, and $D_{EBL}$.** EL spectra for HT:ET ratios of (**a**) 90:10, (**b**) 50:50, and (**c**) 10:90, measured at $J_0$ = 3 mA/cm$^2$. Each panel shows three configurations: $D_{ref}$ (top), $D_{HTL}$ (middle), and $D_{EBL}$ (bottom). A 0.5 nm-thick red phosphorescent dopant bis(2-methyldibenzo[f,h]quinoxaline)(acetylacetonate)iridium(III) ($Ir(MDQ)_2(acac)$) was used as a sensing layer and inserted at $x$ = 2.5, 7.5, 12.5, 17.5, 22.5 and 27.5 nm apart from the EBL/EML interface. Blue and red shaded areas represent the emission from the EML and the sensing layer, respectively.

EZs were obtained by spectrally decomposing the EL spectra of the sensing devices into two components–blue-emitting EML and red-emitting sensitizer–by using the following equations:

$$I_{\mathrm{EL}}(\lambda, x) = a_{\mathrm{EML}}(x) I_{\mathrm{EML}}(\lambda, x) + a_{\mathrm{sens}}(x) I_{\mathrm{sens}}(\lambda, x). \tag{S1}$$

Here, $I_{\mathrm{EL}}$ represents the EL intensity of sensitized devices as a function of wavelength $\lambda$ and sensitizer positions $x$. $I_{\mathrm{EL}}$ can be expressed as a linear summation of the EL spectra from the EML ($I_{\mathrm{EML}}$) and the sensitizer ($I_{\mathrm{sens}}$), weighted by $a_{\mathrm{EML}}$ and $a_{\mathrm{sens}}$, respectively. Then, the relative local exciton density $N_{\mathrm{sens}}(x)$ at $x$ can be obtained as follows:

$$N_{\mathrm{sens}}(x) = EQE(x) \cdot \frac{1}{\eta_{\mathrm{out}}(x)} \cdot \frac{\int a_{\mathrm{sens}}(x) I_{\mathrm{sens}}(\lambda, x)\, \lambda\, d\lambda}{\int I_{\mathrm{EL}}(\lambda, x)\, \lambda\, d\lambda}. \tag{S2}$$

Here, $EQE(x)$ is the EQE of the sensing device with the sensing layer at $x$ and $\eta_{\mathrm{out}}(x)$ denotes the calculated out-coupling efficiency of red-emitting sensitizers at $x$, determined via the point dipole model. The integral ratio on the right-hand side of **Eq. (S2)** represents the fraction of photons emitted from sensitizers relative to the total emitted photons.

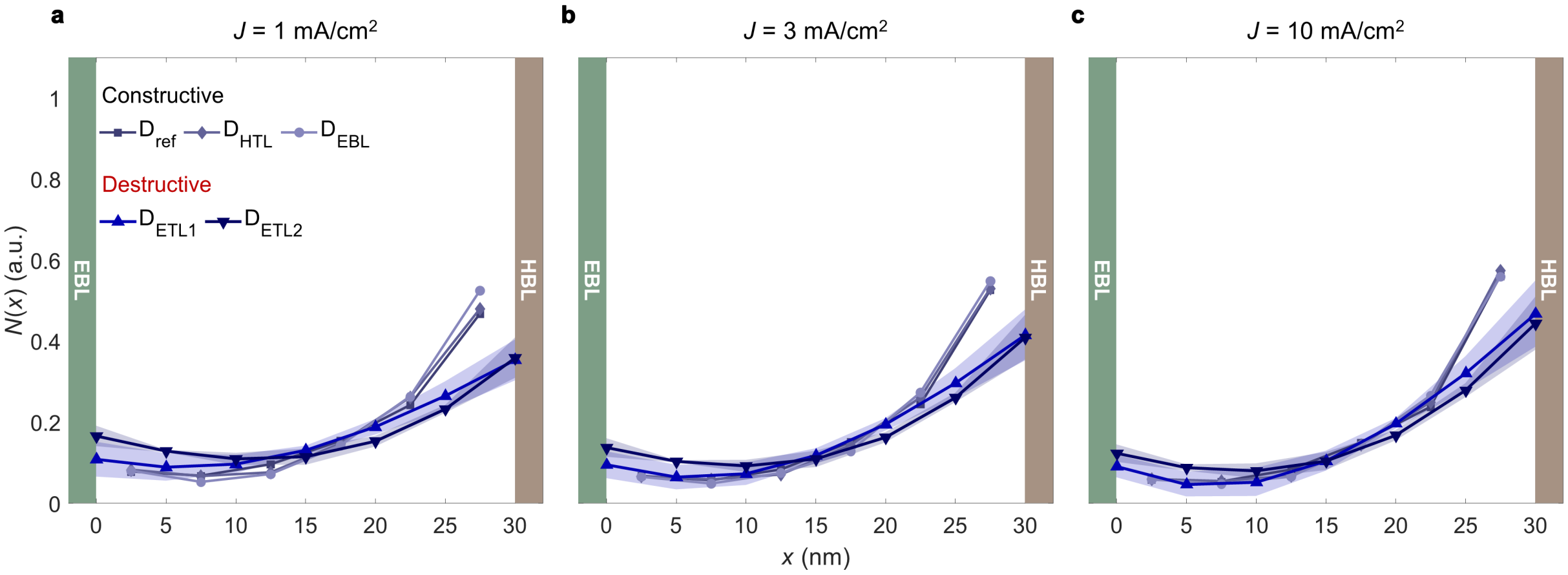

**Fig. S6 | EZ reconstruction at various current densities.** Reconstructed EZs for $D_{ETL1}$ and $D_{ETL2}$ (cohost ratio 50:50) at $J$ = (**a**) 1, (**b**) 3, and (**c**) 10 mA/cm$^2$. For comparative cross-validation, the EZs for $D_{ref}$, $D_{HTL}$, and $D_{EBL}$ extracted using the sensing-layer method are included. The close agreement across all evaluated current densities indicates that EZ invariance is maintained throughout the operational range. Here, the same $\mathbf{A}_{ex}$ was used consistently for EZ reconstruction across all current densities, as the PL spectrum of the EML remains stable across the relevant range of optical excitation densities (**Supplementary Fig. S1**).

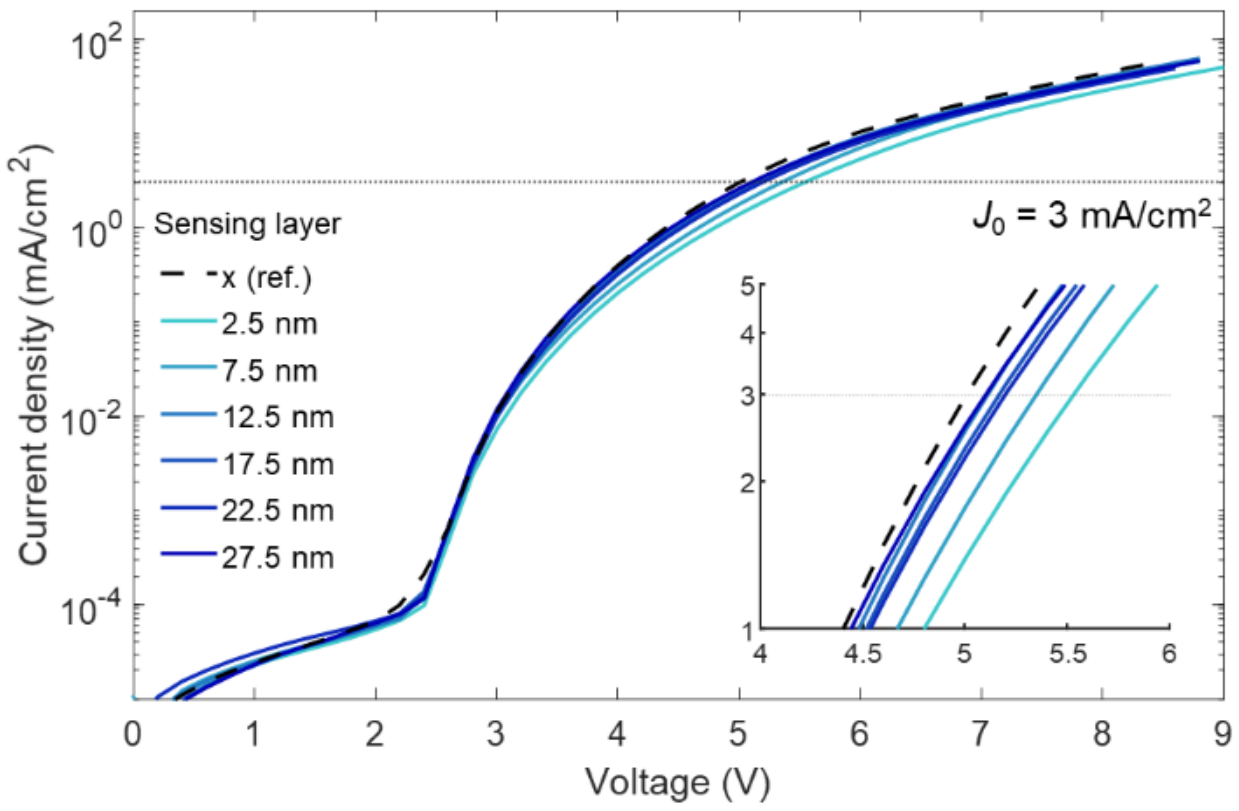

**Fig. S7 | Perturbation induced by the sensing layer.**

| | Position of the sensing layer (nm) | | | | | | |
|---|---|---|---|---|---|---|---|
| | x (ref.) | 2.5 | 7.5 | 12.5 | 17.5 | 22.5 | 27.5 |
| $V_0$ (V) [a] | 5.01 | 5.52 | 5.34 | 5.10 | 5.16 | 5.19 | 5.09 |

[a] Driving voltage at $J_0 = 3$ mA/cm$^2$

**Table S3 | Driving voltages of the devices with sensing layers.**

*J-V* characteristics of $D_{ref}$ (HT:ET ratio = 90:10) with a sensing layer (0.5 nm-thick red phosphorescent dopant $Ir(MDQ)_2(acac)$) at various positions. Compared to the device without a sensing layer (black dashed line), those with incorporated sensing layers exhibit increased resistance. This resistive behavior is particularly pronounced as the sensing layer is positioned closer to the EBL/EML interface. This position-dependent resistive behavior suggests that the internal charge dynamics of the device are altered by the sensing layer.

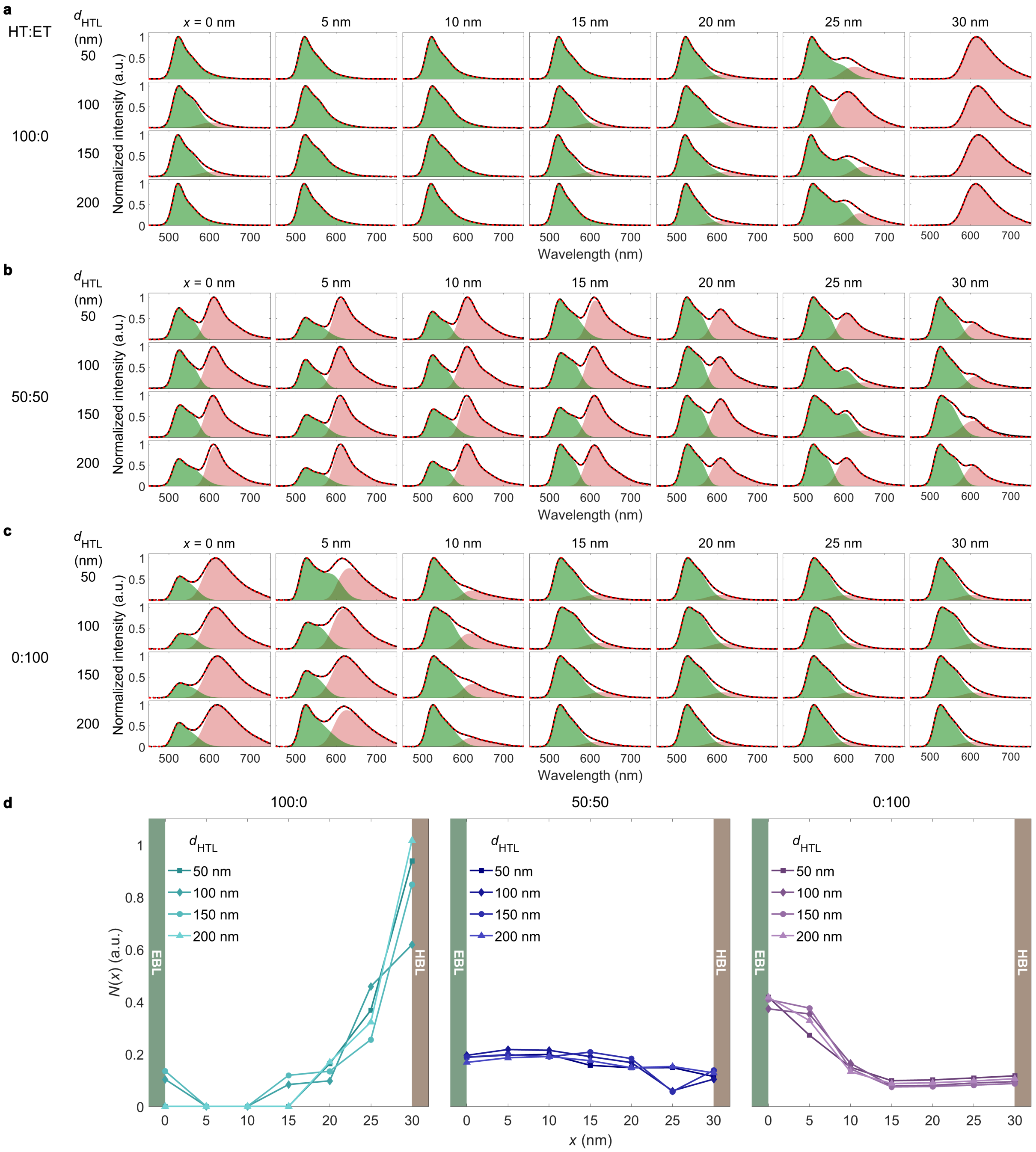

**Fig. S8 | EZ-invariance with respect to HTL thickness in green phosphorescent OLEDs. a–c,** EL spectra for HT:ET ratios of (**a**) 100:0, (**b**) 50:50, and (**c**) 0:100, measured at $J_0$ = 10 mA/cm$^2$. Each panel shows devices with HTL thickness 50, 100, 150 and 200 nm, arranged from top to bottom. Green and red shaded areas represent the emission from the EML and the sensing layer ($Ir(MDQ)_2(acac)$, 0.5 nm), respectively. The sensing layer was inserted at $x$ = 0, 5, 10, 15, 20, 25, and 30 nm from the EBL/EML interface. **d**, EZs extracted using the sensing-layer method for the corresponding devices.

To further examine the invariance of the EZ with respect to CTL thickness, we conducted the sensing-layer method on green phosphorescent OLEDs by systematically varying the HTL thickness. The device structure consisted of: ITO 70 nm as an anode / 4,4′-cyclohexylidenebis[N,N-bis(4-methylphenyl)benzenamine] (TAPC) as a HTL / 4,4',4"-tris(carbazol-9-yl)triphenylamine (TCTA) 5 nm as an EBL / EML 30 nm / 4,6-bis(3,5-di(pyridin-3-yl)phenyl)-2-methylpyrimidine (B3PYMPM) 40 nm as an ETL / Liq 1.5 nm as an EIL / aluminum (Al) 100 nm as a cathode. The EML employed a cohost system of TCTA and B3PYMPM, with host ratios of 100:0, 50:50, and 0:100 (HT:ET) to modulate charge balance and EZ. A green phosphorescent dopant, bis[2-(2-pyridinyl-N)phenyl-C]iridium(III) ($Ir(ppy)_2(acac)$), was uniformly doped at a concentration of 8% in the EML.

**Figs. S8a–c** show EL spectra of these devices measured at $J_0 = 10$ $mA/cm^2$. The EZs extracted using **Eq. (S1–2)** are presented in **Fig. S8d**. Crucially, devices with identical HT:ET ratios exhibited nearly identical exciton distributions for different HTL thicknesses. These results indicate that the EZ is largely independent of the bulk transport properties of the CTL, suggesting that our findings can be extended to various material systems.

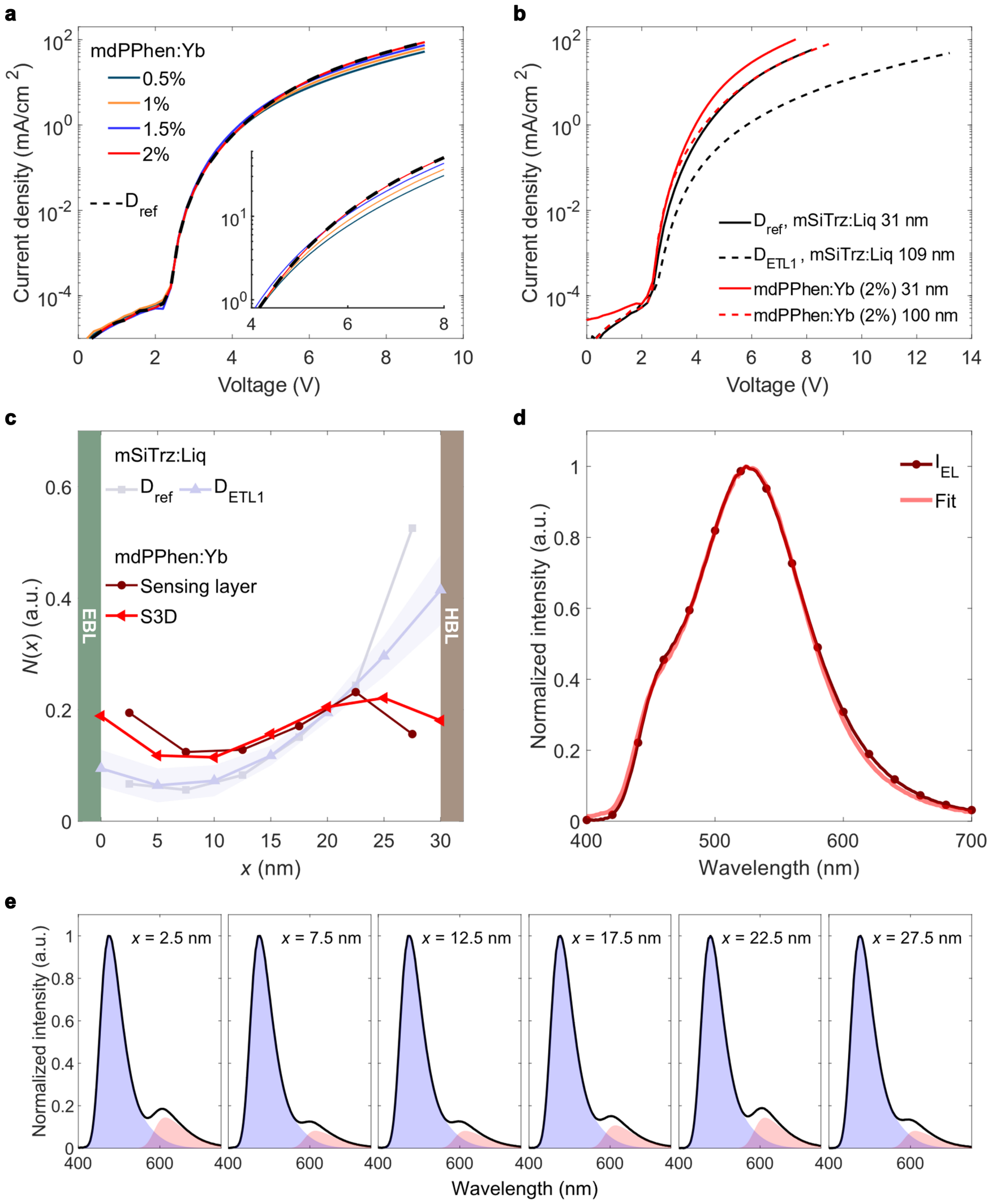

**Fig. S9 | *J-V* curve matching via material substitution.** **a,** *J-V* characteristics of devices utilizing an alternative mdPPhen:Yb (100 nm) ETL with varying Yb doping concentrations (0.5 to 2%). The 2% concentration is identified to achieve macroscopic electrical matching with the reference device ($D_{ref}$, mSiTrz:Liq 31 nm ETL). **b,** *J-V* characteristics of $D_{ref}$, $D_{ETL1}$ (mSiTrz:Liq 109 nm), and the material-substituted mdPPhen:Yb (2%) devices at 31 nm ($D_{sub,31}$, constructive interference) and 100 nm ($D_{sub,100}$, destructive interference) ETL thicknesses. **c,** Reconstructed EZ profiles. The profiles for $D_{ref}$ and $D_{sub,31}$ were extracted via the sensing-layer method, whereas the profile for $D_{sub,100}$ was extracted via the S3D framework. **d,** Measured and reconstructed EL spectra for $D_{sub,100}$, using S3D. **e,** EL spectra of the sensing-layer devices used to extract the EZ for $D_{sub,31}$.

To test whether matching *J-V* characteristics through CTL material substitution preserves the EZ, we fabricated comparative devices in which the native mSiTrz:Liq ETL was replaced with mdPPhen:Yb ($D_{sub}$). Tuning the Yb doping to 2% matched the *J-V* characteristics of the 100 nm mdPPhen:Yb device to those of $D_{ref}$ (**Fig. S9a, b**). However, the EZs extracted by the sensing-layer method ($D_{ref}$ and $D_{sub,31}$) and by S3D ($D_{sub,100}$) show that the EZs of the $D_{sub}$ devices differ from those of $D_{ref}$ and $D_{ETL1}$ despite this *J-V* curve matching (**Fig. S9c**). $D_{sub,31}$ and $D_{ref}$ have the same ETL thickness and were both measured by the sensing-layer method, so their difference reflects the ETL material. In this stack, *J-V* curve matching by material substitution therefore did not preserve the EZ, which suggests that changes in the transport material, for example, interfacial energy offsets, can alter the exciton distribution. This is consistent with the approach of S3D, which keeps the native material and modulates only the CTL thickness.

The S3D and sensing-layer profiles agree in the broad distribution ($k \leq 2$) and in a weak dip-and-peak modulation near the HBL interface. The latter is a higher-order feature ($k \geq 3$) that S3D alone cannot resolve (**Supplementary Fig. S28**), and it is not used for interpretation.

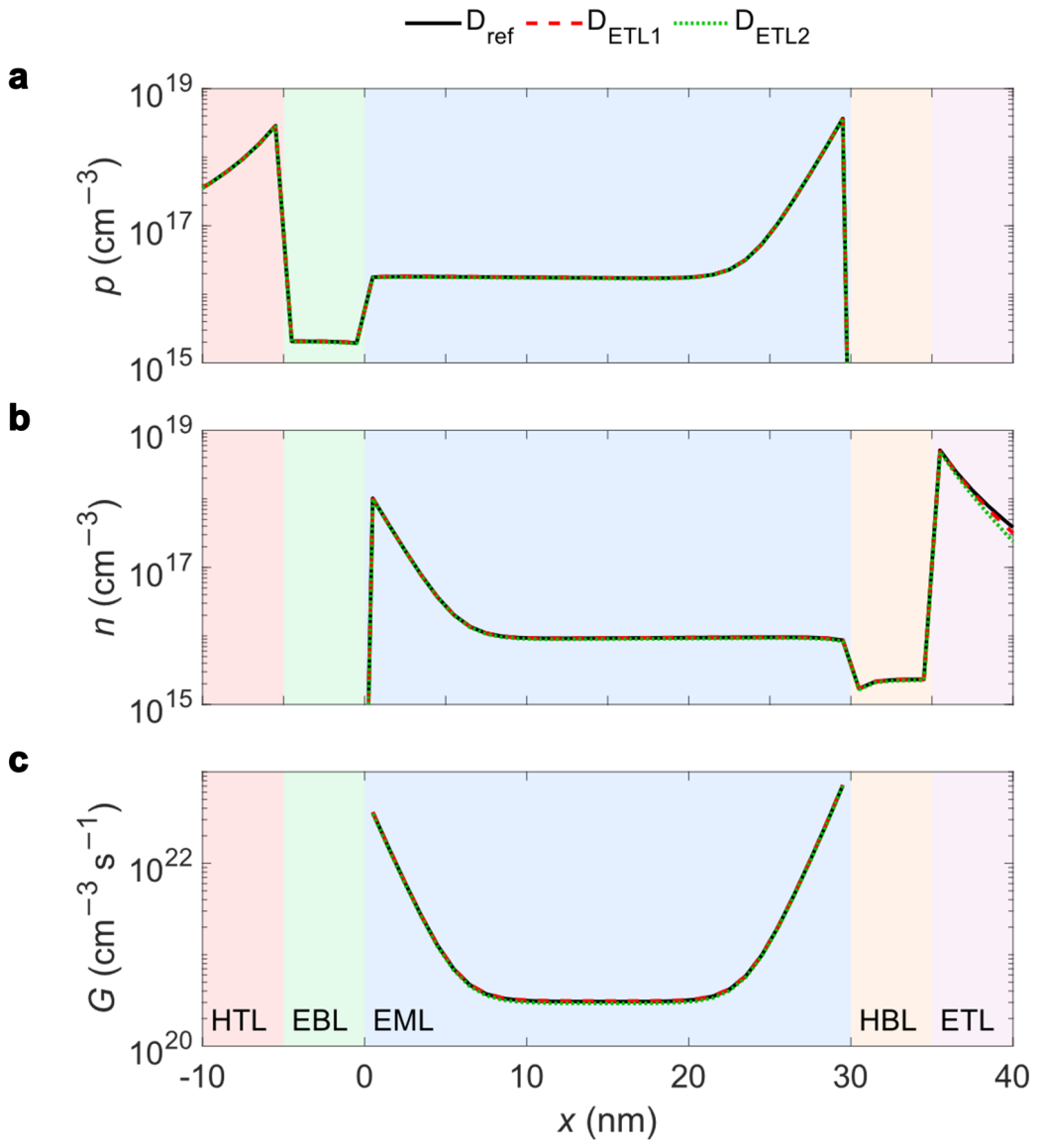

**Fig. S10 | Calculated charge and exciton profiles of $D_{ref}$, $D_{ETL1}$, and $D_{ETL2}$.** Calculated densities of (**a**) hole, (**b**) electron, and (**c**) exciton generation rate of $D_{ref}$ ($d_{ETL}$ = 31 nm), $D_{ETL1}$ ($d_{ETL}$ = 109 nm), and $D_{ETL2}$ ($d_{ETL}$ = 250 nm) at $J_0$ = 3 $mA/cm^2$.

| Material / Layer | $\mu_{h,0}$ [a] ($cm^2/V·s$) | $\beta_h$ [b] ($cm^{0.5}/V^{0.5}$) | $\mu_{e,0}$ [c] ($cm^2/V·s$) | $\beta_e$ [d] ($cm^{0.5}/V^{0.5}$) | Thickness (nm) |
| --- | --- | --- | --- | --- | --- |
| BCFN / HTL | $5.0×10^{-5}$ | $1.0×10^{-3}$ | $1.0×10^{-8}$ | $1.0×10^{-3}$ | 60 |
| SiCzCz / EBL | $1.0×10^{-5}$ | $1.0×10^{-3}$ | $1.0×10^{-8}$ | $1.0×10^{-3}$ | 5 |
| SiCzCz:SiTrzCz2 :5CzBN / EML | $1.0×10^{-6}$ | $1.0×10^{-3}$ | $1.0×10^{-5}$ | $1.0×10^{-3}$ | 30 |
| mSiTrz / HBL | $1.0×10^{-8}$ | $1.0×10^{-3}$ | $5.0×10^{-6}$ | $1.0×10^{-3}$ | 5 |
| mSiTrz:Liq / ETL | $1.0×10^{-8}$ | $1.0×10^{-3}$ | $1.0×10^{-5}$ | $1.0×10^{-3}$ | 31 / 109 / 250 |

[a] Zero-field hole mobility. [b] Poole-Frenkel factor of hole.
[c] Zero-field electron mobility. [d] Poole-Frenkel factor of electron.

**Table S4 | Charge transport parameters used in the drift-diffusion simulation.**

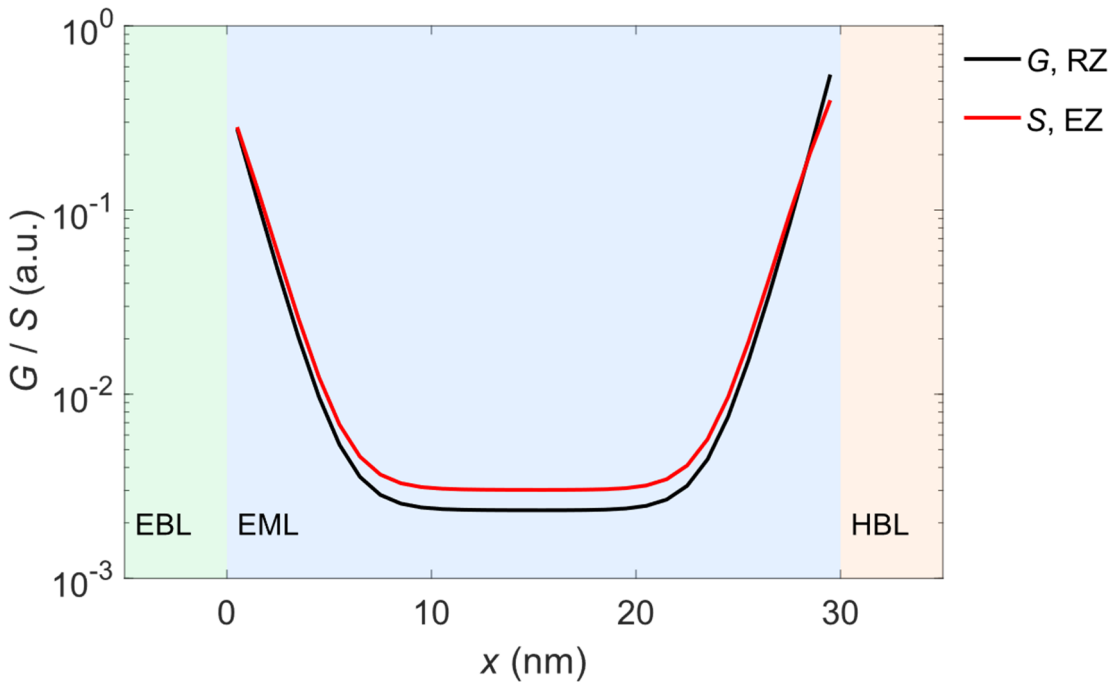

**Fig. S11 | Recombination zone versus emission zone.** Calculated spatial profiles of recombination zone (RZ, $G$) and emission zone (EZ, $S$) of $D_{ref}$ at $J_0 = 3$ mA/cm$^2$.

| $\tau_S$ [a] (s) | $\tau_T$ [b] (s) | $k_{ISC}$ [c] ($s^{-1}$) | $k_{RISC}$ [d] ($s^{-1}$) | $k_{ST}$ [e] ($cm^3\ s^{-1}$) | $k_{SP}$ [f] ($cm^3\ s^{-1}$) | $k_{TT}$ [g] ($cm^3\ s^{-1}$) | $k_{TP}$ [h] ($cm^3\ s^{-1}$) |
|---|---|---|---|---|---|---|---|
| $6.35×10^{-9}$ | $1.21×10^{-5}$ | $1.57×10^{8}$ | $4.33×10^{5}$ | $1.0×10^{-12}$ | $1.0×10^{-13}$ | $1.0×10^{-12}$ | $1.0×10^{-13}$ |

[a] Singlet exciton lifetime. [b] Triplet exciton lifetime.

[c] Intersystem crossing rate constant. [d] Reverse intersystem crossing rate constant.

[e] Singlet-triplet annihilation rate constant. [f] Singlet-polaron annihilation rate constant.

[g] Triplet-triplet annihilation rate constant. [h] Triplet-polaron annihilation rate constant.

**Table S5 | Exciton dynamics parameters used in Fig. S11.**

**Fig. S10** shows the calculated hole ($p$), electron ($n$), and exciton generation rate ($G$) profiles at a fixed $J_0 = 3$ mA/cm$^2$ of $D_{ref}$ ($d_{ETL} = 31$ nm), $D_{ETL1}$ ($d_{ETL} = 109$ nm), and $D_{ETL2}$ ($d_{ETL} = 250$ nm) using a multilayer drift-diffusion simulation. Here, the local exciton generation rate $G(x) = \gamma n(x)p(x)$ physically represents the recombination zone (RZ) established by charge transport and injection. Even with an eightfold increase in ETL thickness (250 nm), the spatial distributions of $p$, $n$, and $G$ within the EML remain virtually identical.

While this drift-diffusion analysis indicates that the underlying charge recombination profile ($G$, or RZ) is decoupled from CTL thickness, the optical S3D framework experimentally probes the spatial distribution of radiative excitons, defined as the emission zone (EZ). In **Fig. S11**, we extend this model to account for subsequent exciton dynamics to elucidate the direct physical correlation between the RZ and the observable EZ.

$$G(x,t) = \gamma \cdot n(x,t) \cdot p(x,t), \tag{S3}$$

$$\begin{aligned} \frac{dS(x,t)}{dt} = {} & \frac{1}{4}G(x,t) - \frac{1}{\tau_S}S(x,t) - k_{\mathrm{ISC}}S(x,t) + k_{\mathrm{RISC}}T(x,t) - k_{ST}S(x,t)T(x,t) \\ & - k_{SP}S(x,t)[n(x,t) + p(x,t)], \end{aligned} \tag{S4}$$

$$
\begin{aligned}
\frac{dT(x,t)}{dt} = {} & \frac{3}{4}G(x,t) - \frac{1}{\tau_T}T(x,t) + k_{\mathrm{ISC}}S(x,t) - k_{\mathrm{RISC}}T(x,t) - k_{TT}T(x,t)T(x,t) \\
& - k_{TP}T(x,t)[n(x,t) + p(x,t)].
\end{aligned}
\tag{S5}
$$

Here, $S$ and $T$ denote the singlet- and triplet-exciton densities as functions of position ($x$) and time ($t$), while $n$ and $p$ represent the free electron and hole densities from the drift-diffusion simulation.

The first terms in **Eq. (S4–5)** describe the generation of singlet and triplet excitons, respectively, through Langevin recombination of free electrons and holes. Accordingly, the spatial distribution of the total Langevin recombination rate ($G$) is defined as the primary RZ. The singlet and triplet generation terms are obtained using the corresponding spin-statistical generation fractions.

The second terms in **Eq. (S4–5)** represent the intrinsic decay of singlet and triplet excitons with their respective lifetimes, $\tau_S$ and $\tau_T$. Here, $k_{\mathrm{ISC}}$ and $k_{\mathrm{RISC}}$ denote the rate constants for intersystem crossing and reverse intersystem crossing, respectively. $k_{ST}$, $k_{SP}$, $k_{TT}$, and $k_{TP}$ denote the rate constants for singlet-triplet, singlet-polaron, triplet-triplet, and triplet-polaron annihilation, respectively.

In a TADF OLED, the local emission-rate profile is primarily given by the radiative singlet decay ($\mathrm{EZ} = S/\tau_S$). This final radiative emission profile corresponds to the EZ reconstructed by S3D.

As demonstrated in **Fig. S11**, although subsequent exciton dynamics slightly broaden the profile, the spatial shape of the EZ is predominantly dictated by the underlying RZ ($G$). More importantly, because the exciton continuity equations are spatially sourced by the generation term $G(x)$, identical RZ profiles would result in identical steady-state EZ profiles under the same kinetic parameters. Consequently, from the perspective of charge transport and injection dynamics, the invariance of the RZ directly implies the invariance of the EZ across varying CTL thicknesses, providing theoretical support for the S3D framework.

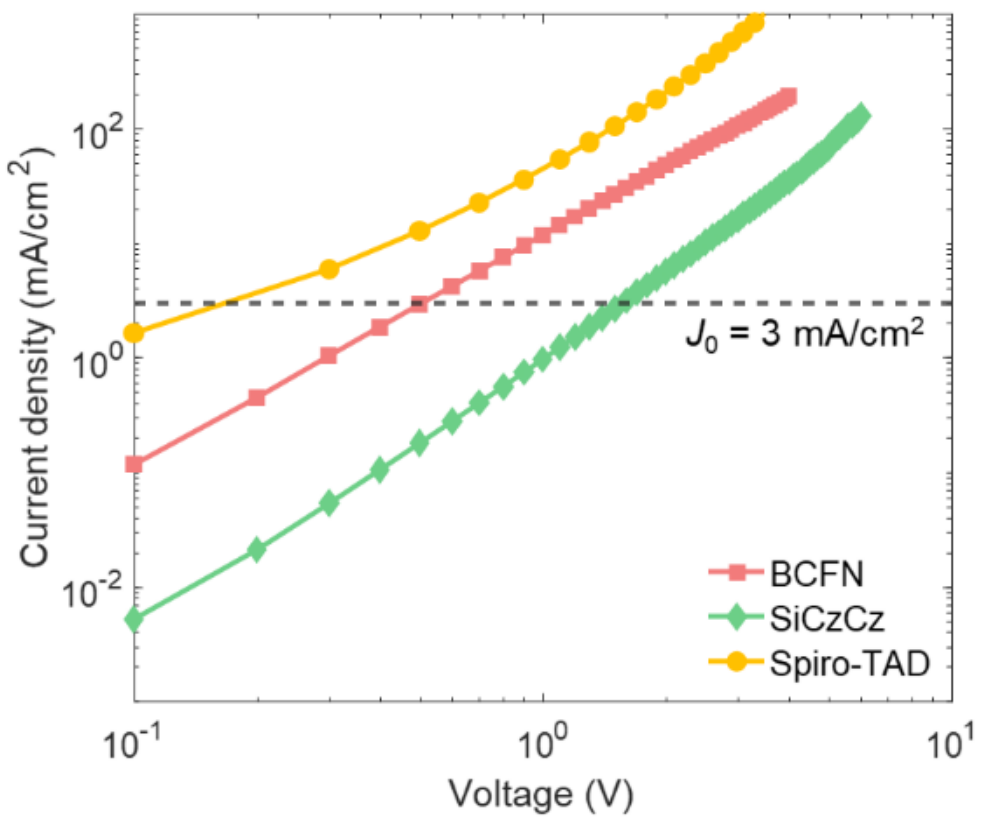

**Fig. S12 | *J-V* characteristics of HODs for BCFN, SiCzCz and Spiro-TAD.**

| | **BCFN** | **SiCzCz** | **Spiro-TAD** |
| --- | --- | --- | --- |
| $V_0$ (V) [a] | 0.51 | 1.57 | 0.16 |
| $\mu_h$ ($cm^2/V \cdot s$) [b] | $3.35 \times 10^{-5}$ | $3.51 \times 10^{-6}$ | $3.22 \times 10^{-4}$ |
| | $\mu_0$ | $0.105\mu_0$ | $9.59\mu_0$ |

[a] Operating voltage of the HOD at $J_0$ = 3 mA/cm$^2$.

[b] Effective hole mobility at $J_0$ = 3 mA/cm$^2$.

**Table S6 | Calculated hole mobilities of BCFN, SiCzCz and Spiro-TAD.**

To determine the hole mobilities of BCFN, SiCzCz and Spiro-TAD, hole-only devices (HODs) were fabricated with the following structure: ITO (150 nm) / $MoO_3$ (10 nm) / target material (100 nm) / 4,4′-bis(N-carbazolyl)-1,1′-biphenyl (CBP, 3 nm) / $MoO_3$ (10 nm) / Al (100 nm). The effective hole mobility ($\mu_h$) at $J_0$ = 3 mA/cm$^2$ was calculated based on the operating voltage ($V_0$) using the Space Charge Limited Current (SCLC) model:

$$J_0 = \frac{9}{8} \varepsilon \varepsilon_0 \mu_h \frac{V_0^2}{L^3}, \tag{S6}$$

where $\varepsilon$ is the relative permittivity of the organic material (assumed to be 3.5), $\varepsilon_0$ is the vacuum permittivity and $L$ is the thickness of the target material (100 nm).

| | $\mathbf{D_{\Delta 0}}$ | $\mathbf{D_{\Delta H}}$ | $\mathbf{D_{\Delta\Delta}}$ |
| --- | --- | --- | --- |
| Anode | ITO (150 nm) | | |
| HIL | SiCzCz:$MoO_3$<br>(15%, 10 nm) | HAT-CN (10 nm) | |
| HTL | SiCzCz<br>(60, 260, 460 nm) | Spiro-TAD<br>(60, 260, 460 nm) | Spiro-TAD<br>(50 nm) |
| | | | BCFN<br>(10 nm) |
| EBL | SiCzCz (5 nm) | | |
| EML | SiCzCz:SiTrzCz2:5CzBN (42.5:42.5:15%, 30 nm) | | |
| HBL | mSiTrz (5 nm) | | |
| ETL | mSiTrz:Liq (50%, 109 nm) | | |
| EIL | Liq (1.5 nm) | | |
| Cathode | Al (100 nm) | | |

**Table S7 | Device structures of energy-offset-modulated OLEDs.** A total of seven devices were fabricated for the energy offset experiment: $D_{\Delta 0}$ and $D_{\Delta H}$ (HTL thicknesses: 60, 260, and 460 nm) and $D_{\Delta\Delta}$ (total HTL thickness 60 nm).

Note that S3D remains valid even for the hole-barrier-free device ($D_{\Delta 0}$) because destructive interference is induced by modulating the ETL thickness—where electron transport remains injection-limited—independently of the HTL-side modifications.

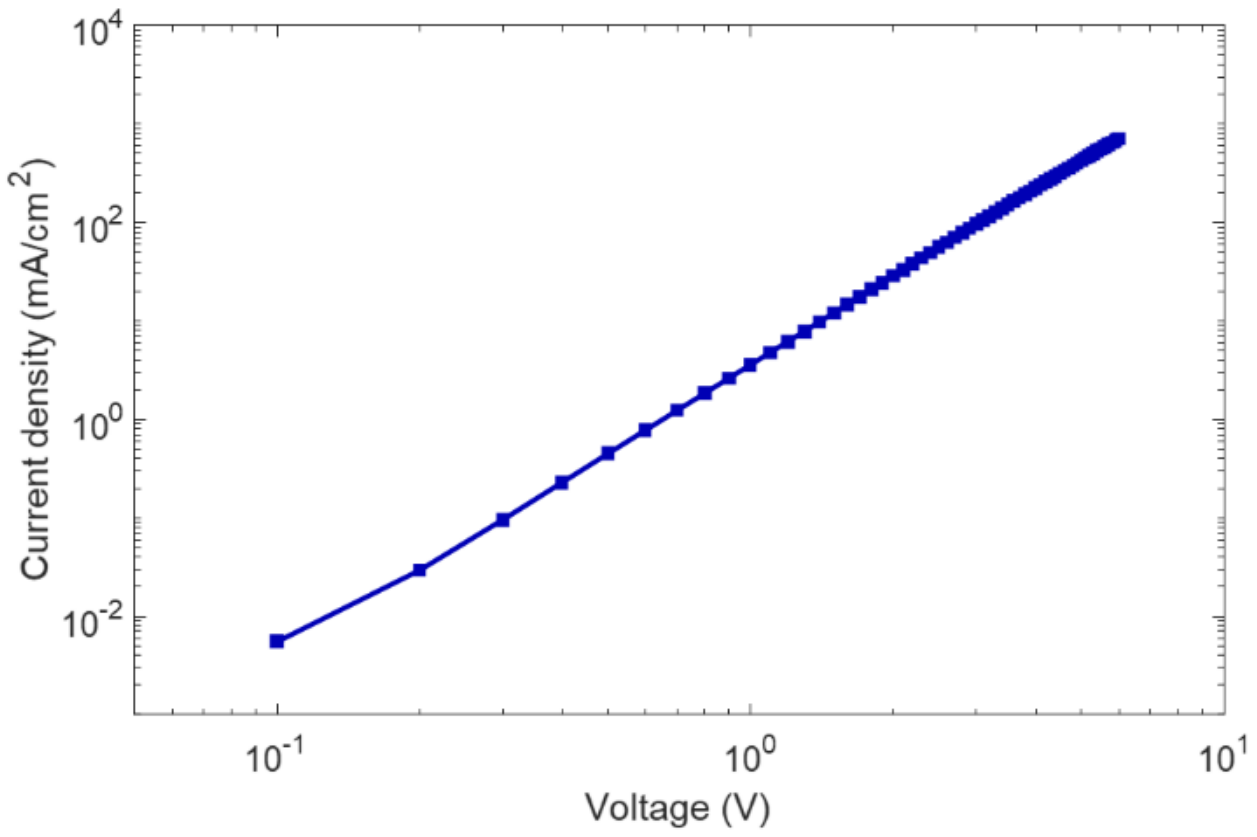

**Fig. S13 | Near-Ohmic hole injection of $D_{\Delta 0}$.** To verify the injection characteristics of $D_{\Delta 0}$, a HOD was fabricated with the following structure: ITO (150 nm) / SiCzCz:$MoO_3$ (15%, 10 nm) / SiCzCz (60 nm) / $MoO_3$ (10 nm) / Al (100 nm), replicating the hole-transporting architecture of $D_{\Delta 0}$. We found that $D_{\Delta 0}$ exhibits near-Ohmic injection behavior, as the current density scales closely with $V^2$, characteristic of space-charge-limited conduction.

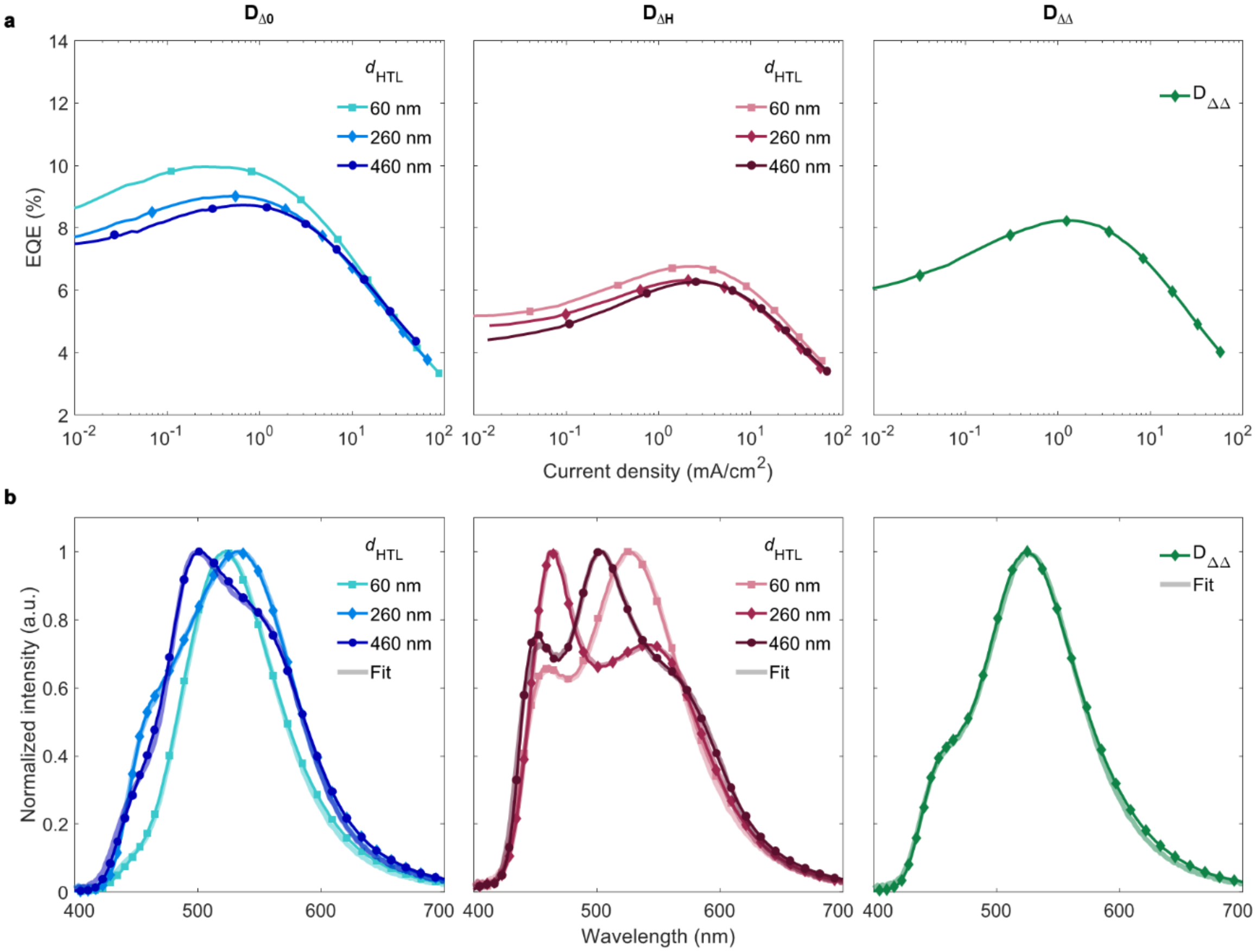

**Fig. S14 | EQE-*J* and EL spectra of energy-offset-modulated OLEDs.** (**a**) EQE-*J* and (**b**) EL spectra of $D_{\Delta 0}$, $D_{\Delta H}$, and $D_{\Delta\Delta}$. In **b**, the measured EL spectra ($\mathbf{I}_{EL}$, solid lines with symbols) are captured by the calculated spectra ($\mathbf{A}_{ex}\mathbf{N}$, shaded curves).

| | $D_{\Delta 0}$ | | | $D_{\Delta H}$ | | | $D_{\Delta\Delta}$ |
| --- | --- | --- | --- | --- | --- | --- | --- |
| $d_{HTL}$ (nm) | 60 | 260 | 460 | 60 | 260 | 460 | 60 |
| Residual norm [a] $\lVert \mathbf{I}_{EL} - \mathbf{A}_{ex}\mathbf{N} \rVert_2$ | 0.026 | 0.025 | 0.035 | 0.026 | 0.017 | 0.029 | 0.028 |

[a] $\mathbf{I}_{EL}$ is normalized ($\lVert \mathbf{I}_{EL} \rVert_2 = 1$).

**Table S8 | Residual norms for Fig. S14.**

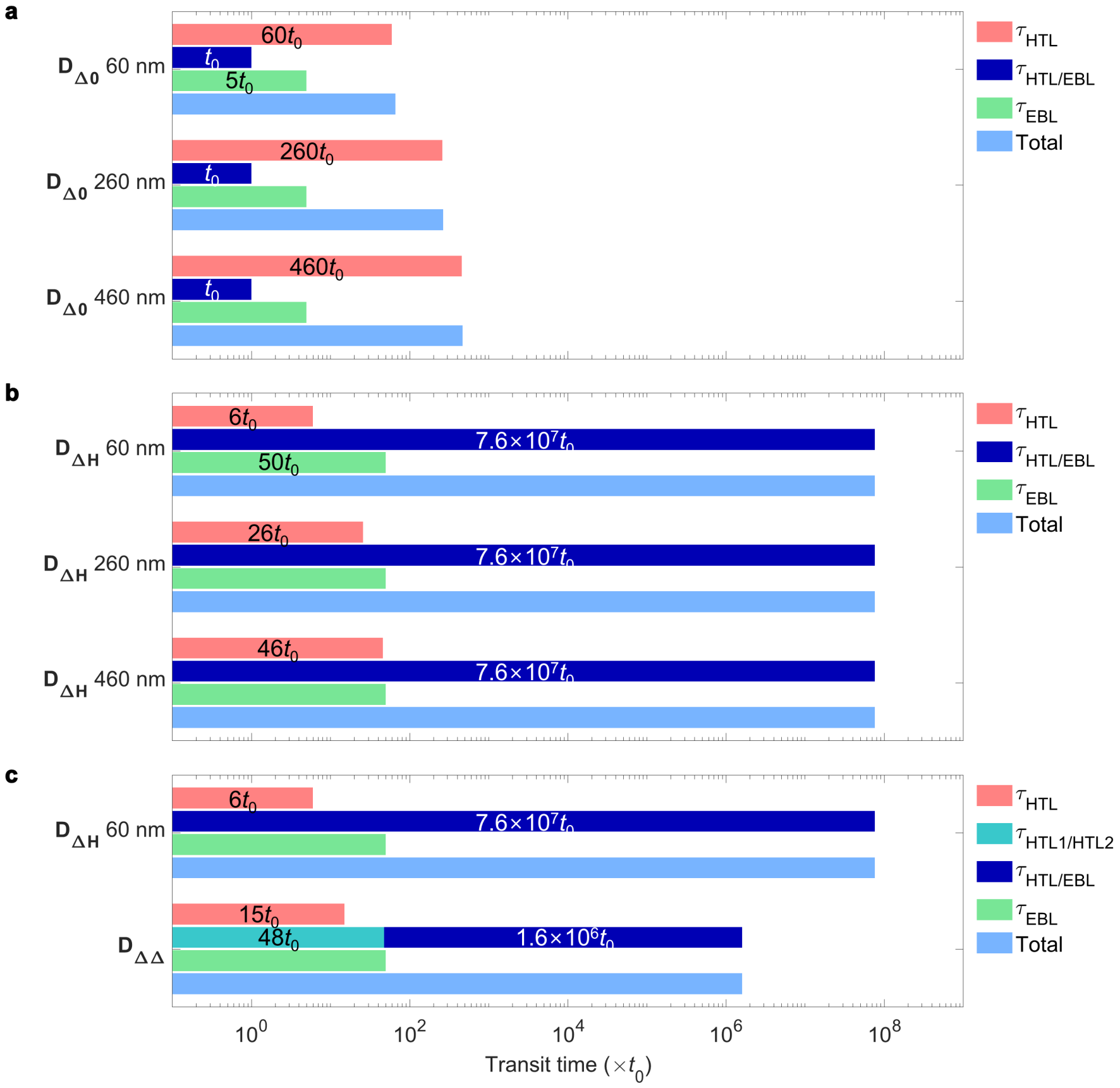

**Fig. S15 | Calculated hole transit times in energy-offset-modulated OLEDs.** **a**, $D_{Δ0}$. **b**, $D_{ΔH}$. **c**, $D_{ΔΔ}$, compared with $D_{ΔH,60}$.

For $D_{Δ0}$ (**Fig. S15a**), $τ_{HTL}$ is larger than $τ_{HTL/EBL}$, causing the total transit time to vary substantially with HTL thickness. In contrast, for $D_{ΔH}$ (**Fig. S15b**), $τ_{HTL}$ is much smaller than $τ_{HTL/EBL}$, rendering the total transit time nearly insensitive to changes in HTL thickness. Meanwhile, **Fig. S15c** demonstrates that even with the same HTL thickness (60 nm) and total energy offset (0.47 eV), the total transit time can be reduced by distributing the offset into smaller steps.

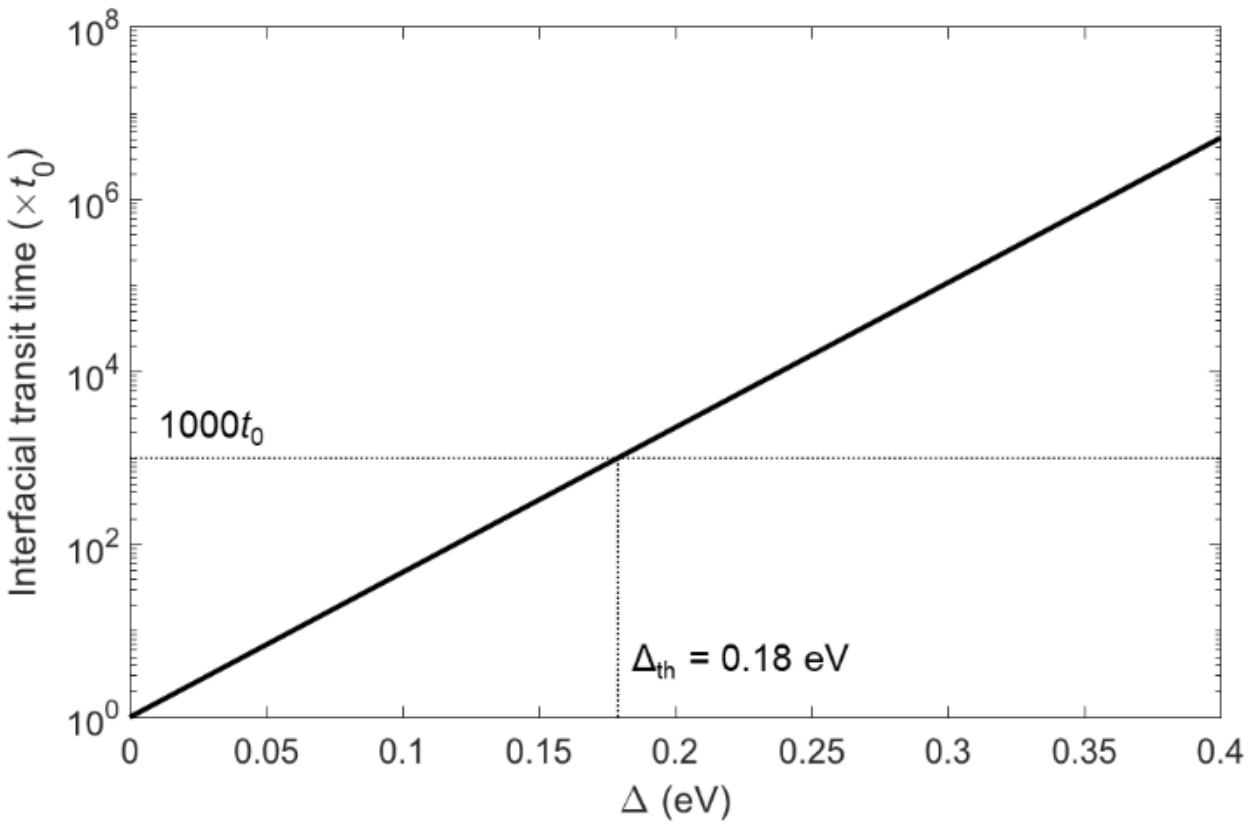

**Fig. S16 | Threshold for the dominance of interfacial injection.** The interfacial transit time, $\exp(\Delta/k_BT)t_0$, is plotted as a function of $\Delta$ at room temperature ($T = 300$ K). The injection time crosses $1000t_0$ at $\Delta = 0.18$ eV. This indicates that for barriers above this level, the interfacial injection time becomes the dominant scale, exceeding the transit time shifts induced by CTL thickness modulations required for S3D (< 100 nm) by more than one order of magnitude.

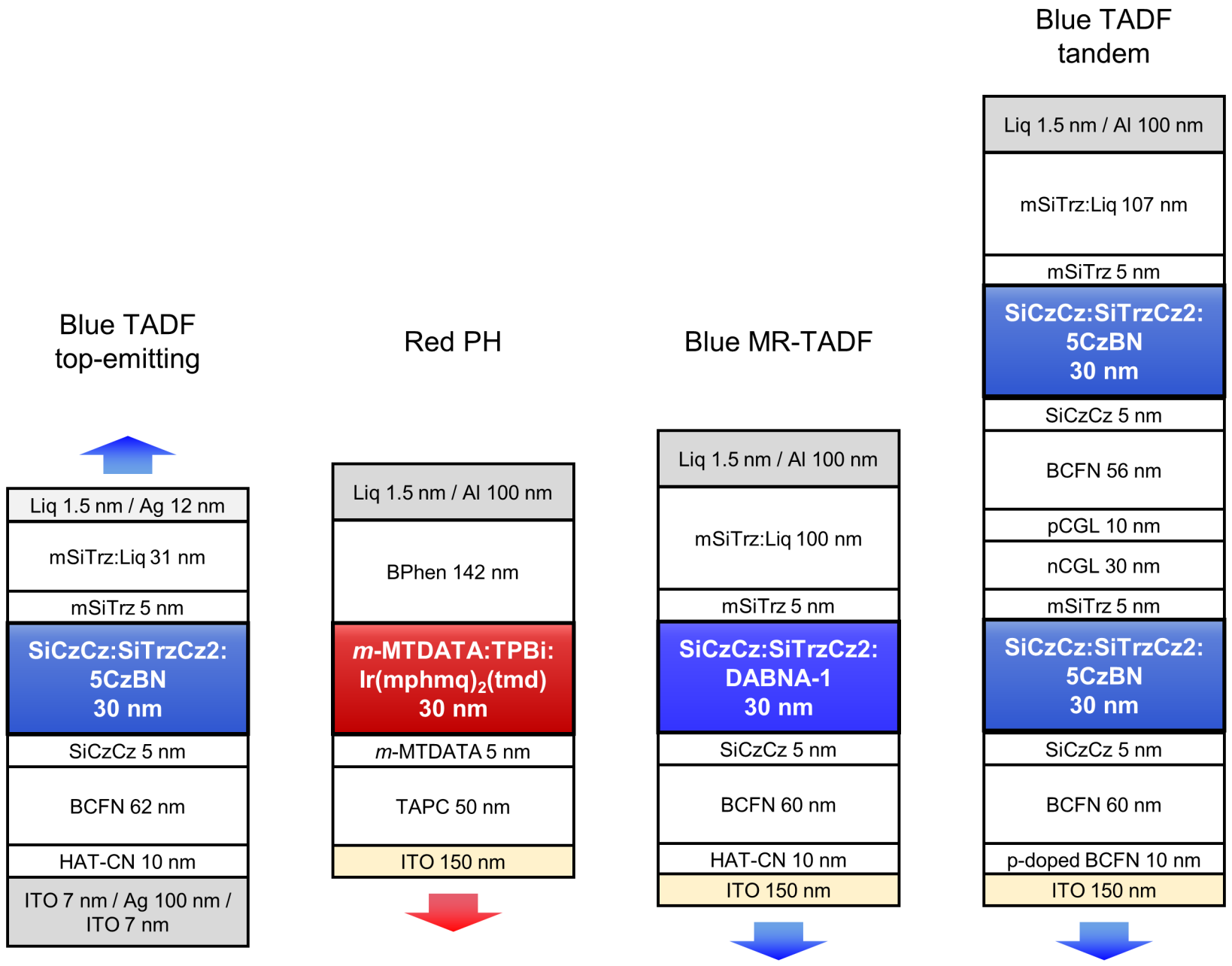

**Fig. S17 | Device structures for Fig. 4.**

[Blue TADF top-emitting OLED] ITO 7 nm, Silver (Ag) 100 nm and ITO 7 nm as an anode / HAT-CN 10 nm as an HIL / BCFN 62 nm as an HTL / SiCzCz 5 nm as an EBL / 30 nm EML consisting of a blue TADF emitter, 5CzBN, doped at 15% into a cohost matrix, SiCzCz and SiTrzCz2 at a ratio of 90:10, 50:50, and 10:90 / mSiTrz 5 nm as an HBL / mSiTrz:Liq 31 nm at a ratio of 50:50 as an ETL / Liq 1.5 nm as an EIL / Ag 12 nm as a cathode.

[Red phosphorescent bottom-emitting OLED] ITO 150 nm as an anode / TAPC 50 nm as an HTL / 4,4',4''-tris[phenyl(m-tolyl)amino]triphenylamine (*m*-MTDATA) 5 nm as an EBL / 30 nm EML consisting of a red phosphorescent emitter, bis[2-(3,5-dimethylphenyl)-4-methyl-quinoline](acetylacetonate)iridium(III) ($Ir(mphmq)_2(tmd)$), doped at 5% into a cohost matrix, *m*-MTDATA and 2,2',2''-(1,3,5-benzinetriyl)-tris(1-phenyl-1-H-benzimidazole) (TPBi) at a ratio of 90:10, 50:50, and 10:90 / 4,7-diphenyl-1,10-phenanthroline (BPhen) 142 nm as an ETL / Liq 1.5 nm as an EIL / Al 100 nm as a cathode.

[Blue MR-TADF bottom-emitting OLED] ITO 150 nm as an anode / HAT-CN 10 nm as an HIL / BCFN 60 nm as an HTL / SiCzCz 5 nm as an EBL / 30 nm EML consisting of a blue MR-TADF emitter, 5,9-diphenyl-5,9-diaza-13b-boranaphtho[3,2,1-de]anthracene (DABNA-1), doped at 2% into a cohost matrix, SiCzCz and SiTrzCz2 at a ratio of 90:10, 50:50, and 10:90 / mSiTrz 5 nm as an HBL / mSiTrz:Liq 100 nm at a ratio of 50:50 as an ETL / Liq 1.5 nm as an EIL / Al 100 nm as a cathode.

[Blue TADF bottom-emitting tandem OLED] ITO 150 nm as an anode / p-doped (3%) BCFN 10 nm as an HIL / BCFN 60 nm as an HTL / SiCzCz 5 nm as an EBL / 30 nm EML consisting of a blue TADF emitter, 5CzBN, doped at 15% into a cohost matrix, SiCzCz and SiTrzCz2 at a ratio of 90:10, 50:50, and 10:90 / mSiTrz 5 nm as an HBL / Yb-doped electron charge generation layer (CGL) 30 nm / hole CGL 10 nm / BCFN 56 nm as an HTL / SiCzCz 5 nm as an EBL / 30 nm EML consisting of a blue TADF emitter, 5CzBN, doped at 15% into a cohost matrix, SiCzCz and SiTrzCz2 at a ratio of 90:10, 50:50, and 10:90 / mSiTrz 5 nm as an HBL / mSiTrz:Liq 107 nm at a ratio of 50:50 as an ETL / Liq 1.5 nm as an EIL / Al 100 nm as a cathode.

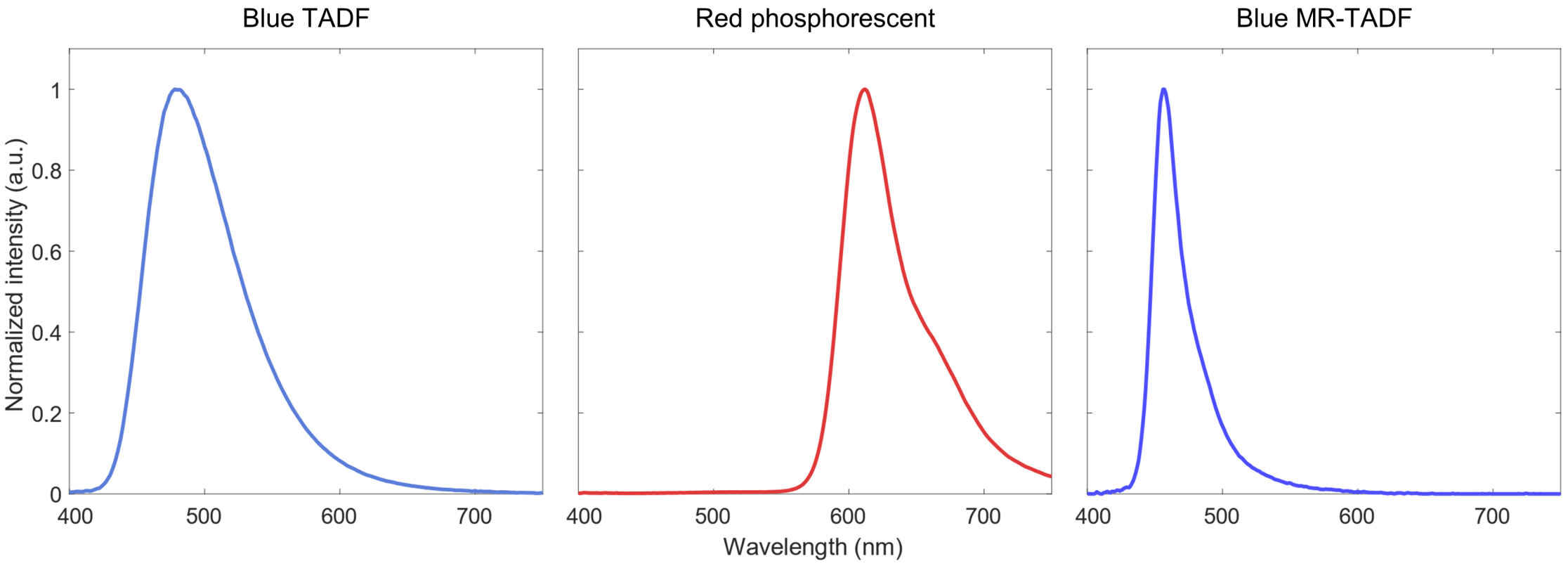

**Fig. S18 | Intrinsic PL spectra of the EMLs in Fig. 4.** Normalized PL spectra of the freestanding EMLs for the blue TADF, red phosphorescent, and blue MR-TADF devices used to compute the position-dependent exciton-emission spectra ($\mathbf{A}_{ex}$) in S3D. Notably, the blue MR-TADF EML exhibits a narrow emission spectrum with a FWHM of 27 nm.

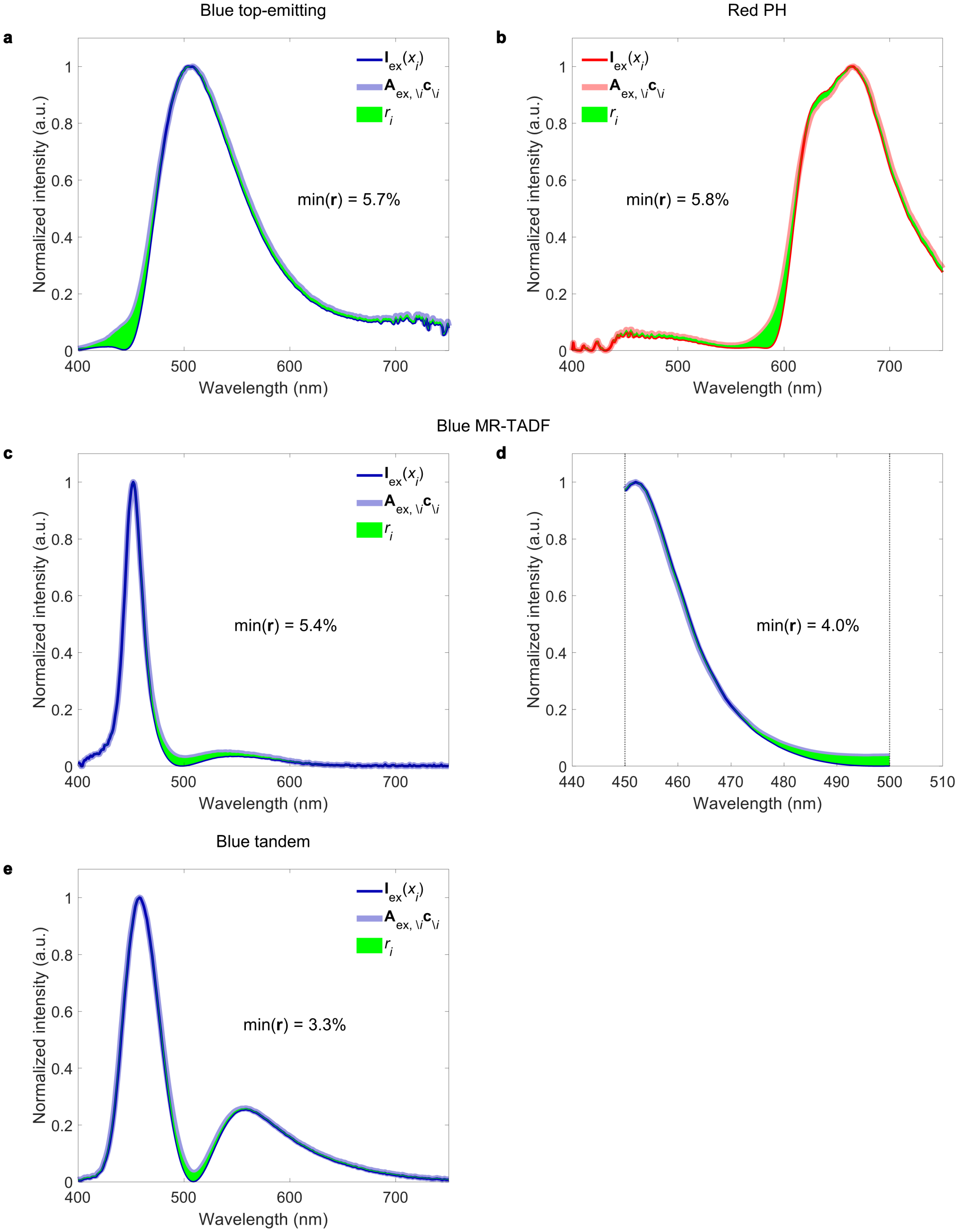

**Fig. S19 | Spectral distinguishability tests for Fig. 4.** Spectral distinguishability tests for (**a**) a top-emitting structure with the blue TADF material 5CzBN, (**b**) a bottom-emitting structure with the red phosphorescent emitter, $Ir(mphmq)_2(tmd)$, (**c–d**) a bottom-emitting structure with the narrowband MR-TADF emitter DABNA-1 and (**e**) a bottom-emitting tandem structure with 5CzBN, all conducted under destructive interference with a spatial interval of $\Delta x = 5$ nm. For DABNA-1, the tests are conducted either (**c**) over the full range (400–750 nm) or (**d**) with the analysis window restricted to a 50 nm range (450–500 nm). In all tests, the minimum residual min(**r**) exceeds the experimental uncertainty threshold $\varepsilon_{th} = 3\%$, supporting the internal consistency of the spectral decomposition.

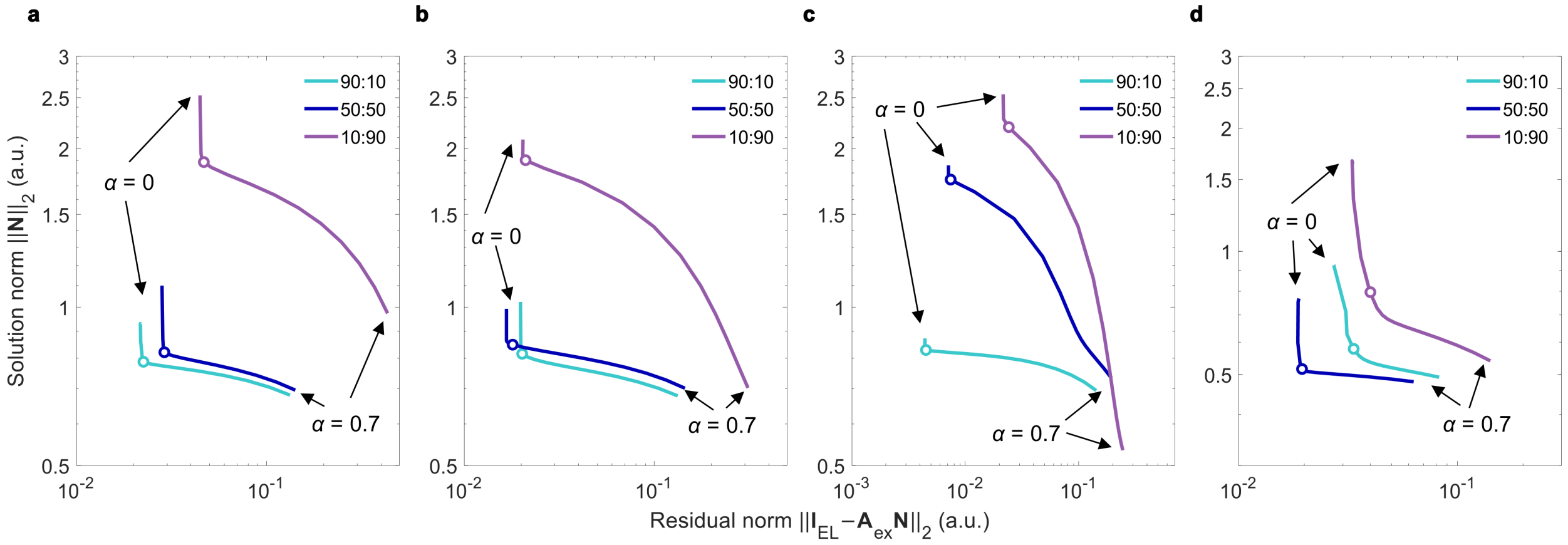

**Fig. S20 | L-curves for Fig. 4.** L-curves obtained via Tikhonov regularization for the spectral decomposition of (**a**) blue TADF top-emitting, (**b**) red phosphorescent, (**c**) blue MR-TADF and (**d**) blue two-stacked OLEDs corresponding to **Fig. 4**.

| Device | Blue TADF | | | Red PH | | | Blue MR-TADF | | | Blue Tandem | | |
| --- | --- | --- | --- | --- | --- | --- | --- | --- | --- | --- | --- | --- |
| Host ratio, HT:ET | 90:10 | 50:50 | 10:90 | 90:10 | 50:50 | 10:90 | 90:10 | 50:50 | 10:90 | 90:10 | 50:50 | 10:90 |
| Optimal $\alpha$ | 0.26 | 0.28 | 0.22 | 0.24 | 0.23 | 0.18 | 0.17 | 0.11 | 0.16 | 0.24 | 0.21 | 0.19 |
| Residual norm [a] $\Vert\mathbf{I}_{EL} - \mathbf{A}_{ex}\mathbf{N}\Vert_2$ | 0.023 | 0.029 | 0.047 | 0.020 | 0.018 | 0.021 | 0.004 | 0.007 | 0.024 | 0.034 | 0.019 | 0.040 |

[a] $\mathbf{I}_{EL}$ is normalized ($||\mathbf{I}_{EL}||_2 = 1$).

**Table S9 | Optimal $\alpha$ and residual norms for Fig. 4.**

To clarify the adaptability of the regularization parameter ($\alpha$), we present the complete L-curves for the diverse architectures investigated in **Fig. 4**—including top-emitting, red phosphorescent, narrowband MR-TADF, and multi-stack tandem OLEDs—in **Fig. S20**, with their quantified optimized parameters summarized in **Table S9**.

As demonstrated across these distinct device configurations, $\alpha$ is not a fixed universal constant but varies individually for each system. The optimal $\alpha$ value is determined case by case, as it depends on the unique microcavity geometry and the complexity of the underlying EZ profile shape.

The selection of $\alpha$ suppresses high-frequency numerical oscillations, yielding smooth EZ solutions that naturally align with the continuous nature of charge transport. By penalizing large-amplitude oscillations, the regularized inversion filters out non-physical, noise-amplified oscillatory artifacts (as illustrated in **Fig. 5d**) while preserving low-order macroscopic features of the exciton distribution without imposing unimodal geometric templates.

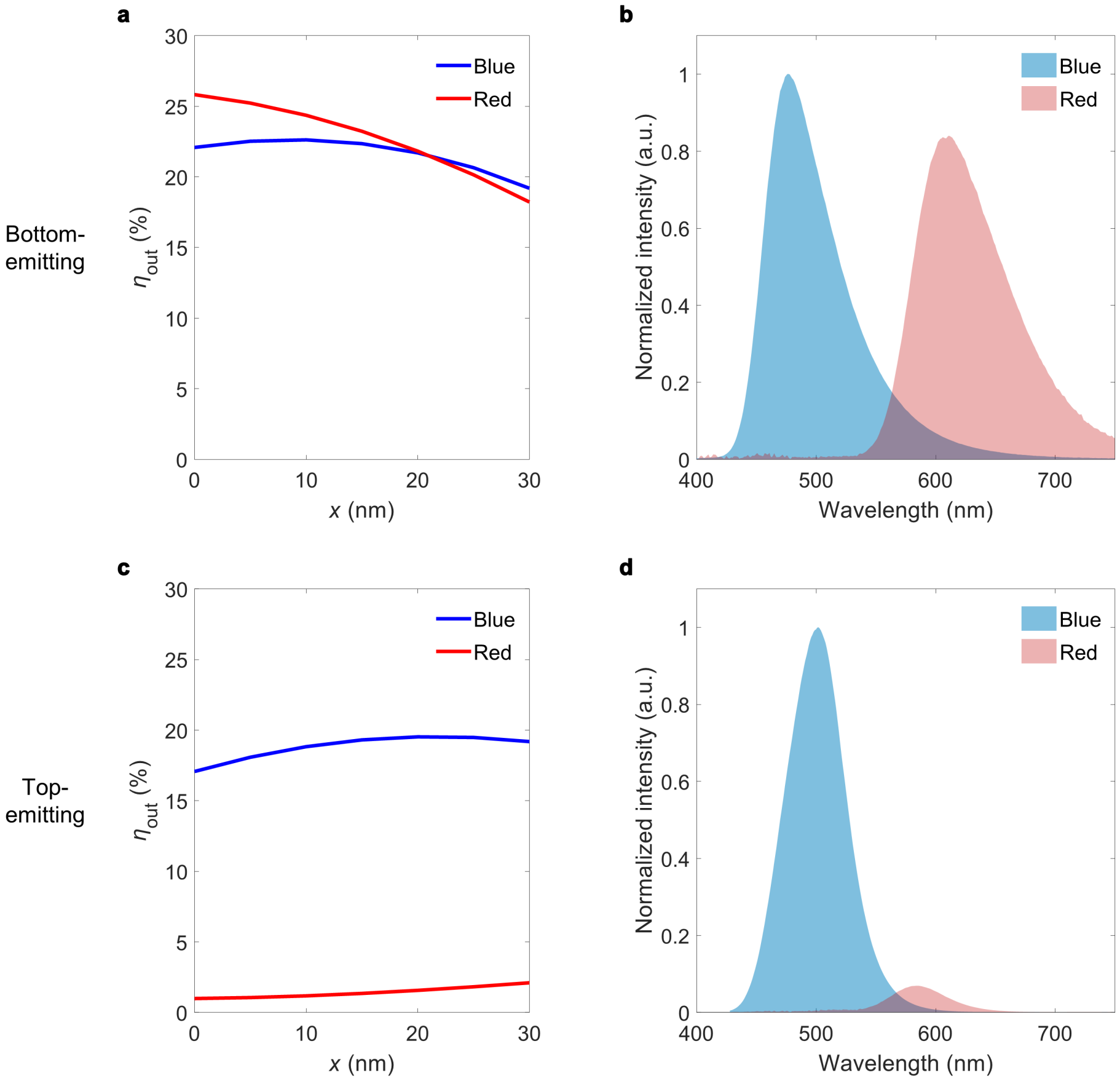

**Fig. S21 | Optical suppression of sensing-dopant emission in top-emitting structures.** Calculated position-dependent outcoupling efficiencies and corresponding emission spectra per generated photon for the blue TADF emitter, 5CzBN, and the red phosphorescent sensing dopant, $Ir(MDQ)_2(acac)$: (**a**) outcoupling efficiencies and (**b**) calculated emission spectra for the bottom-emitting structure ($D_{ref}$, **Fig. 2a**); (**c**) outcoupling efficiencies and (**d**) calculated emission spectra for the top-emitting structure (**Fig. 4a**). In the top-emitting architecture, the red sensing-dopant emission is severely attenuated by strong microcavity interference, preventing signal isolation from the blue emission.

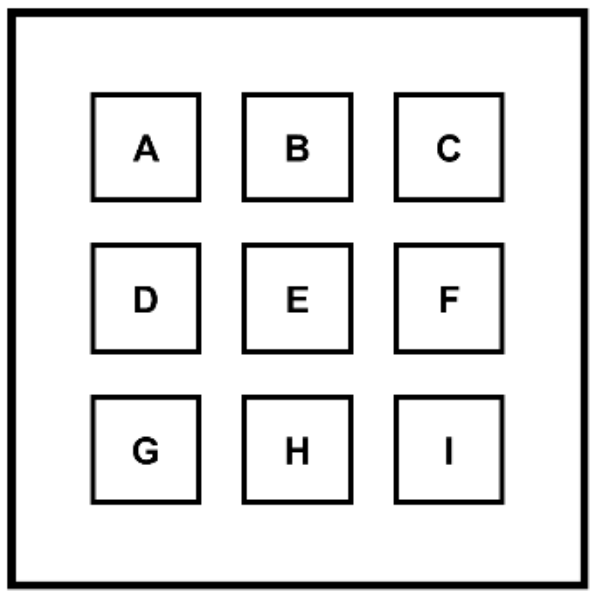

**Fig. S22 | Substrate layout within a single deposition batch.**

| Target thickness (nm) | Measured thickness (nm) [a] | | | | | | | | | Standard deviation (nm) |
|---|---|---|---|---|---|---|---|---|---|---|
| | A | B | C | D | E | F | G | H | I | |
| (100) | 100.1 | 100.3 | 100.3 | 100.3 | 100.6 | 100.3 | 100.0 | 100.5 | 100.0 | 0.19 |
| (200) | 201.3 | 201.3 | 201.2 | 201.0 | 200.8 | 201.2 | 201.7 | 200.9 | 201.0 | 0.25 |
| (300) | 298.0 | 298.3 | 298.2 | 298.1 | 298.2 | 297.9 | 298.4 | 298.5 | 298.7 | 0.24 |

[a] Measured by ellipsometry.

**Table S10 | Position-dependent CTL thickness deviations across the deposition area.**

To evaluate position-to-position CTL thickness deviations across different thickness regimes, nine Si substrates were distributed across the deposition area during three separate deposition batches targeting nominal BCFN thicknesses of 100, 200, and 300 nm. Ellipsometric measurements yielded standard deviations ($\sigma$) of 0.19, 0.25, and 0.24 nm for the 100, 200, and 300 nm targets, respectively. No clear systematic center-to-periphery dependence across the deposition area was observed. Given that a $4\sigma$ level ($\approx$ 99.99% confidence interval) corresponds to a maximum variation of $4\sigma = 1.0$ nm, and that the specified repeatability of the ellipsometer ($\pm 0.03$ nm) is substantially smaller than the observed spatial nonuniformity, these results support adopting $\pm 1$ nm as an experimental bound for CTL thickness uncertainty across the thickness modulation range required by S3D ($< 300$ nm).

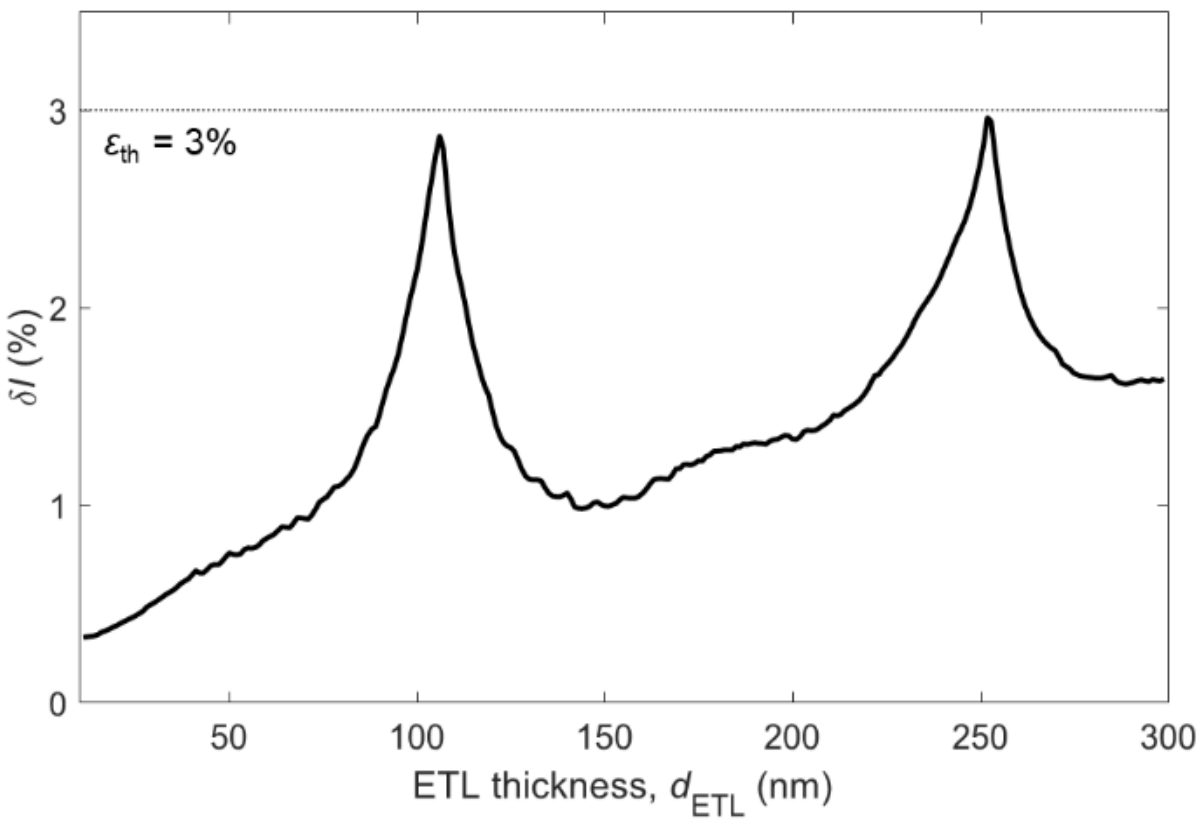

**Fig. S23 | Determination of the experimental uncertainty threshold.** Relative spectral change, $\delta I(d_{\mathrm{ETL}})$, resulting from a 1 nm deviation in ETL thickness.

To evaluate the sensitivity of the S3D method to experimental errors, we analyzed the spectral variations induced by a 1 nm deviation in CTL thickness using 5CzBN-based devices. The relative spectral change, $\delta I(d_{\mathrm{ETL}})$, was calculated as follows:

$$\delta I(d_{\mathrm{ETL}}) \equiv 100 \times \frac{\max_{i} \left\| \mathbf{I}_{\mathrm{ex}}(x_i, d_{\mathrm{ETL}}) - \mathbf{I}_{\mathrm{ex}}(x_i, d_{\mathrm{ETL}} \pm 1\ \mathrm{nm}) \right\|_2}{\left\| \mathbf{I}_{\mathrm{ex}}(x_i, d_{\mathrm{ETL}}) \right\|_2}\ (\%), \tag{S7}$$

where $\mathbf{I}_{\mathrm{ex}}(x_i, d_{\mathrm{ETL}})$ is the emission spectrum of excitons emitting at position $x_i$ within a device of ETL thickness $d_{\mathrm{ETL}}$. Across all positions $x_i$, a 1 nm error in ETL thickness ($d_{\mathrm{ETL}}$ = 10–300 nm) resulted in spectral variations of less than 3%. This indicates that any spectral difference exceeding 3% transcends experimental uncertainty and can be attributed to positional information ($x_i$) rather than deposition-induced artifacts. Consequently, the experimental uncertainty threshold, $\varepsilon_{\mathrm{th}}$, was set at 3% to ensure robust EZ reconstruction.

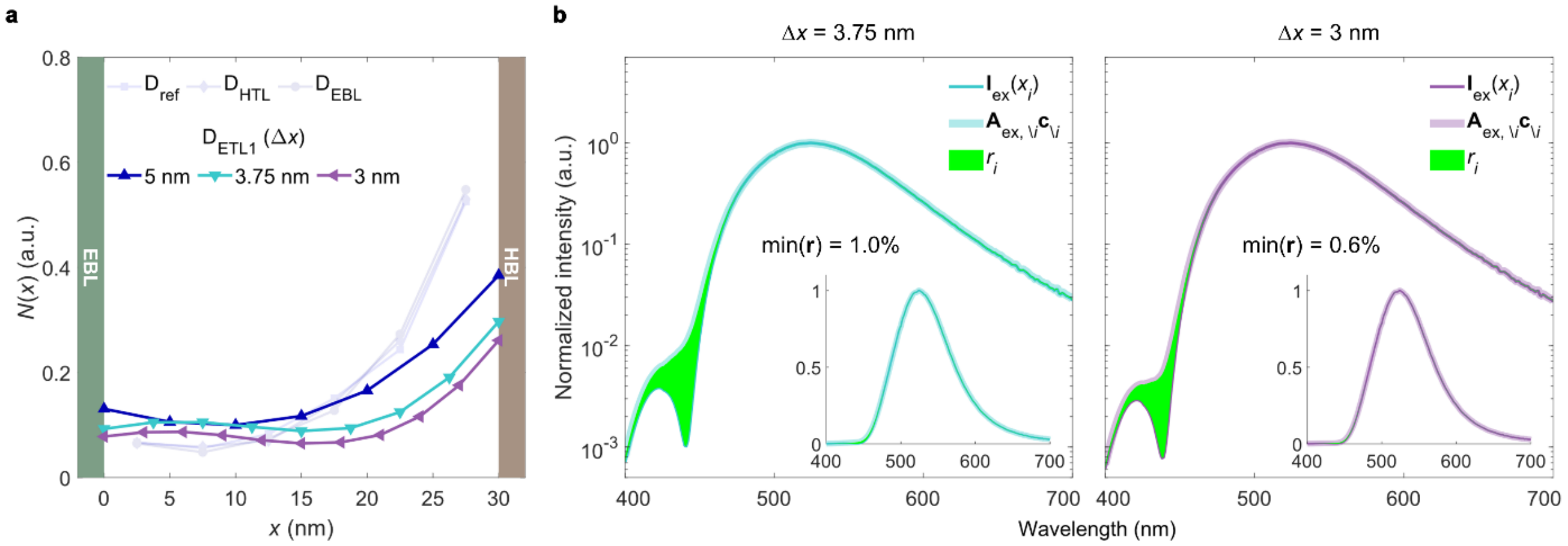

**Fig. S24 | $\Delta x$-dependence on EZ reconstruction.** **a**, Reconstructed EZ profiles for $D_{ETL1}$ (cohost ratio 50:50) evaluated at spatial grid intervals ($\Delta x$) of 5, 3.75, and 3 nm. For comparative cross-validation, the EZs for $D_{ref}$, $D_{HTL}$, and $D_{EBL}$ extracted using the sensing-layer method are included. **b**, Distinguishability test results for $\Delta x$ = 3.75 and 3 nm. For both $\Delta x$ = 3.75 nm and 3 nm, the minimum spectral variations in the distinguishability test stand at 1.0% and 0.6%, respectively, which do not reach the threshold $\varepsilon_{th}$ = 3%.

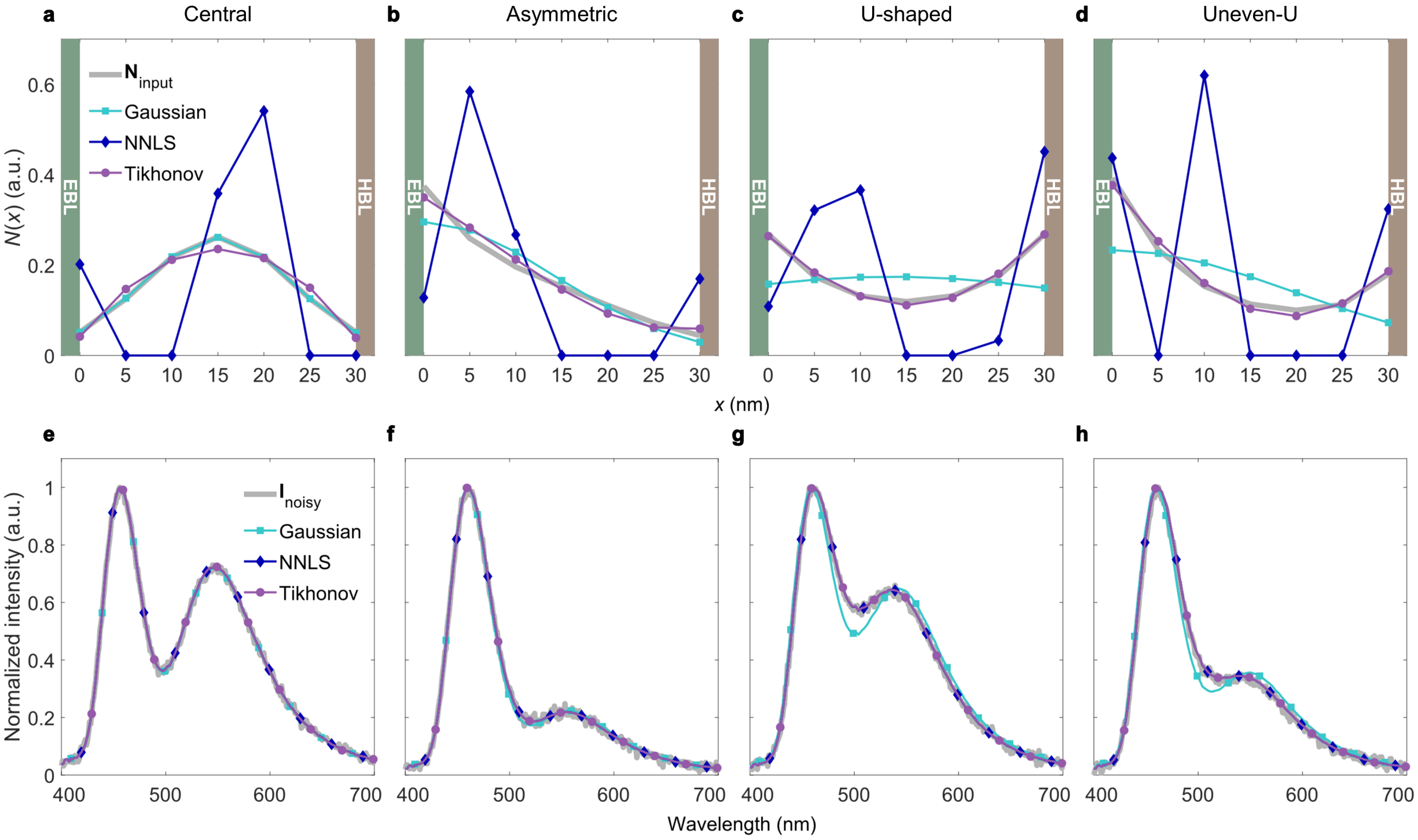

**Fig. S25 | Comparison of mathematical methods.** **a–d**, Within the optically resolvable ($k \leq 2$) regime, prescribed input EZ profiles ($\mathbf{N}_{input}$) and profiles reconstructed from noise-corrupted synthetic spectra ($\mathbf{I}_{noisy}$) of $D_{ETL1}$ via Gaussian fitting, standard non-negative least squares (NNLS), and Tikhonov-regularized NNLS for (**a**) central, (**b**) asymmetric, (**c**) U-shaped, and (**d**) uneven U-shaped profiles. **e–h**, Noise-corrupted synthetic spectra ($\mathbf{I}_{noisy}$, generated by adding 1% Gaussian noise to $\mathbf{I}_{EL} = \mathbf{A}_{ex}\mathbf{N}_{input}$) plotted alongside the corresponding reconstructed EL spectra fitted by each method. For each profile case, identical noisy spectra ($\mathbf{I}_{noisy}$) were applied across all three reconstruction methods to ensure direct comparison.

| Shape | Profile residual [a] | | | Spectrum residual [b] | | |
| --- | --- | --- | --- | --- | --- | --- |
| | Gaussian | NNLS | Tikhonov | Gaussian | NNLS | Tikhonov |
| Central | 0.01 | 1.04 | 0.10 | 0.01 | 0.01 | 0.01 |
| Asymmetric | 0.17 | 0.89 | 0.09 | 0.01 | 0.01 | 0.01 |
| U-shaped | 0.36 | 0.86 | 0.03 | 0.04 | 0.01 | 0.01 |
| Uneven-U | 0.39 | 1.05 | 0.06 | 0.04 | 0.01 | 0.01 |

[a] $||\mathbf{N} - \mathbf{N}_{input}||_2$, $\mathbf{N}_{input}$ is normalized ($||\mathbf{N}_{input}||_2 = 1$).

[b] $||\mathbf{A}_{ex}\mathbf{N} - \mathbf{A}_{ex}\mathbf{N}_{input}||_2$

**Table S11 | Reconstruction errors in Fig. S25.**

We tested the three inversion frameworks across four representative EZ geometries within the optically resolvable ($k \leq 2$) regime (**Supplementary Fig. S28**): central, asymmetric, U-shaped, and uneven U-shaped profiles ($\mathbf{N}_{\text{input}}$; **Figs. S25a–d**). Noise-free EL spectra ($\mathbf{I}_{\text{EL}} = \mathbf{A}_{\text{ex}}\mathbf{N}_{\text{input}}$) were generated using the cavity-encoded basis matrix $\mathbf{A}_{\text{ex}}$ of $\text{D}_{\text{ETL1}}$ and perturbed with 1% Gaussian intensity noise to produce identical target spectra ($\mathbf{I}_{\text{noisy}}$) for Gaussian template fitting, standard NNLS, and Tikhonov-regularized NNLS (**Figs. S25e–h**).

Standard NNLS achieved minimal spectral residuals across all cases, yet failed to reconstruct physical EZ profiles due to severe numerical oscillations. Gaussian template fitting reconstructed both the central and asymmetric profiles, but failed to reproduce the U-shaped and uneven U-shaped profiles—even at the spectral fitting level—due to its unimodal functional constraint. In contrast, Tikhonov-regularized NNLS suppressed unresolvable high-frequency oscillations and reconstructed all four $k \leq 2$ profile geometries.

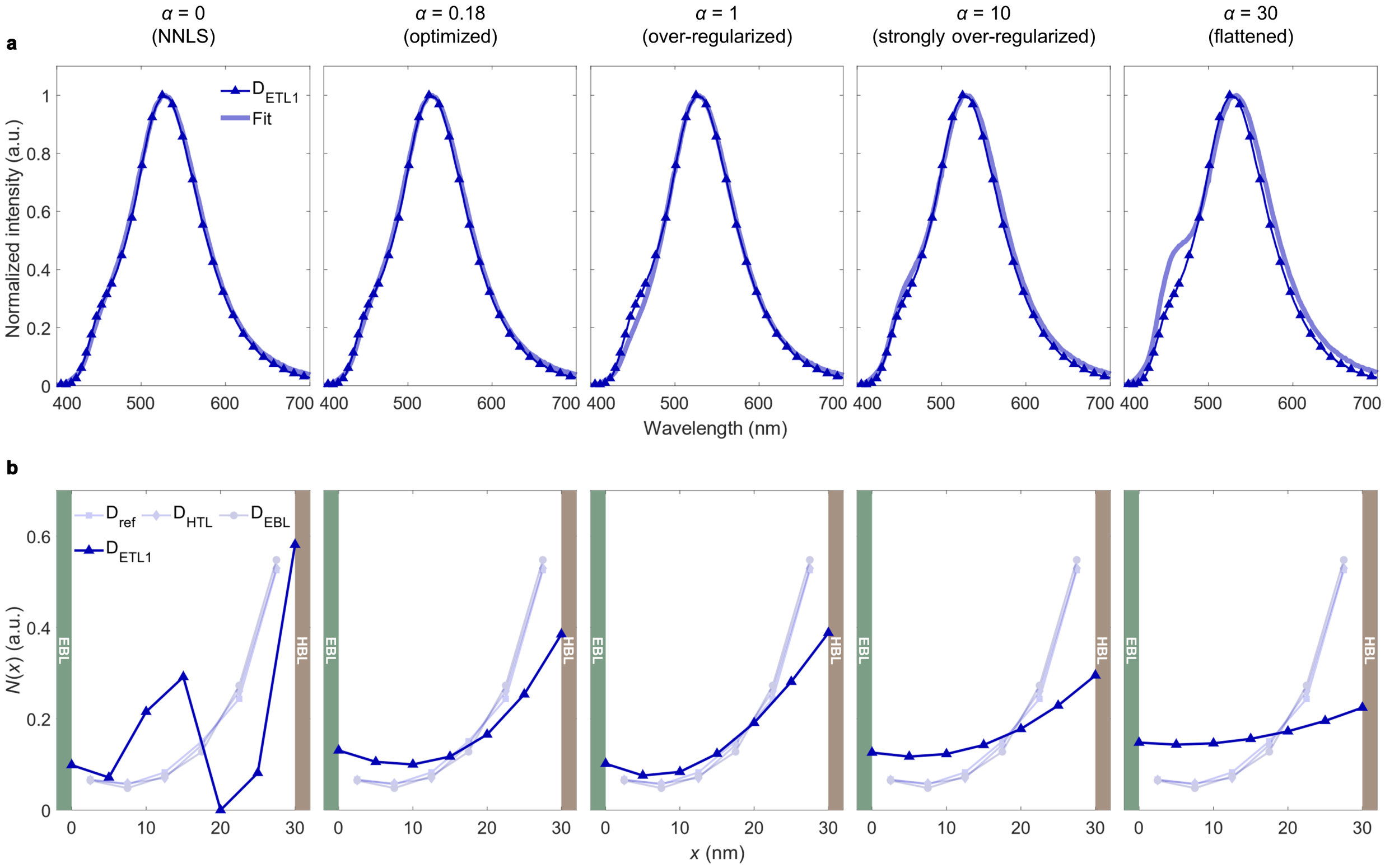

**Fig. S26 | $\alpha$-dependence on EZ reconstruction.** EZ extraction for $D_{ETL1}$ (cohost ratio 50:50) via Tikhonov regularization in five different regimes: (i) unregularized ($\alpha = 0$, NNLS), (ii) optimal ($\alpha = 0.18$, determined by the L-curve in **Fig. 5e**), (iii) over-regularized ($\alpha = 1$), (iv) strongly over-regularized ($\alpha = 10$), and (v) flattened ($\alpha = 30$). **a**, Measured EL spectrum of $D_{ETL1}$ overlaid with reconstructed spectra (shaded curves) for each regime. **b**, Corresponding EZs extracted via S3D. In the unregularized regime ($\alpha = 0$), the decomposition is sensitive to experimental noise, producing severely oscillatory solutions. Conversely, the over-regularized regime ($\alpha = 1$) imposes an excessive penalty leading to an explicit disparity in the spectrum reconstruction, while starting from the strongly over-regularized regime ($\alpha = 10$), spatial variations in $\mathbf{N}$ are over-penalized to the extent that, in the flattened regime ($\alpha = 30$), the reconstructed EZ profile flattens into a nearly uniform distribution. The optimal regularization parameter, $\alpha = 0.18$, yields the result giving both solution stability and high spectral fitting fidelity.

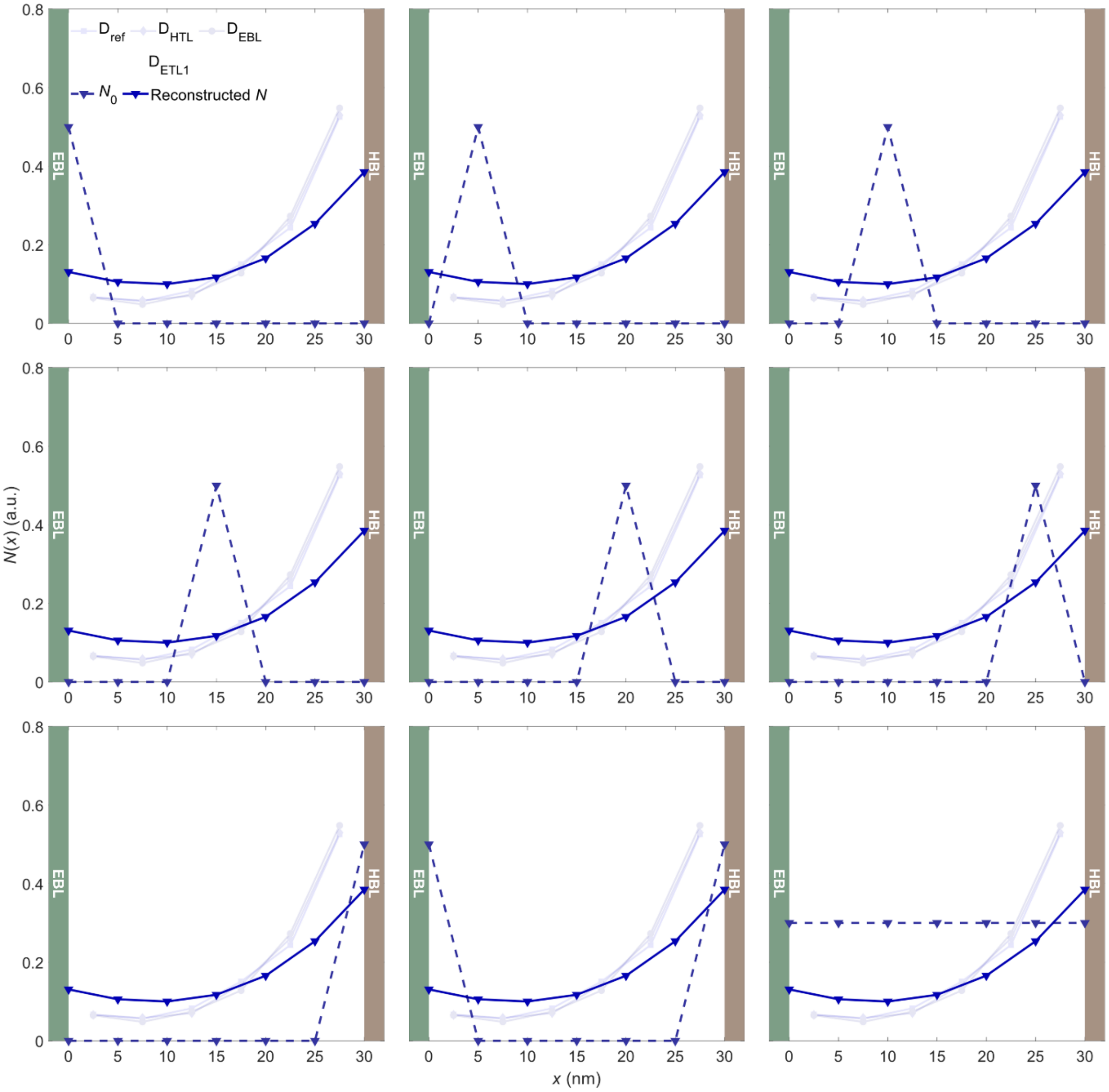

**Fig. S27 | Robustness of EZ reconstruction against initialization conditions.** Reconstructed EZs for $D_{ETL1}$ (cohost ratio 50:50) via S3D with different start points ($N_0$): delta functions at each position—$\delta(x = 0, 5, \ldots, 30 \text{ nm})$, double delta function at the EBL/EML and EML/HBL interface—$\delta(x = 0 \text{ nm}) + \delta(x = 30 \text{ nm})$, and a spatially uniform constant distribution. For comparative cross-validation, the EZs for $D_{ref}$, $D_{HTL}$, and $D_{EBL}$ extracted using the sensing-layer method are included. The converged profiles are virtually identical regardless of the initialization, indicating that the reconstruction is independent of the initial values.

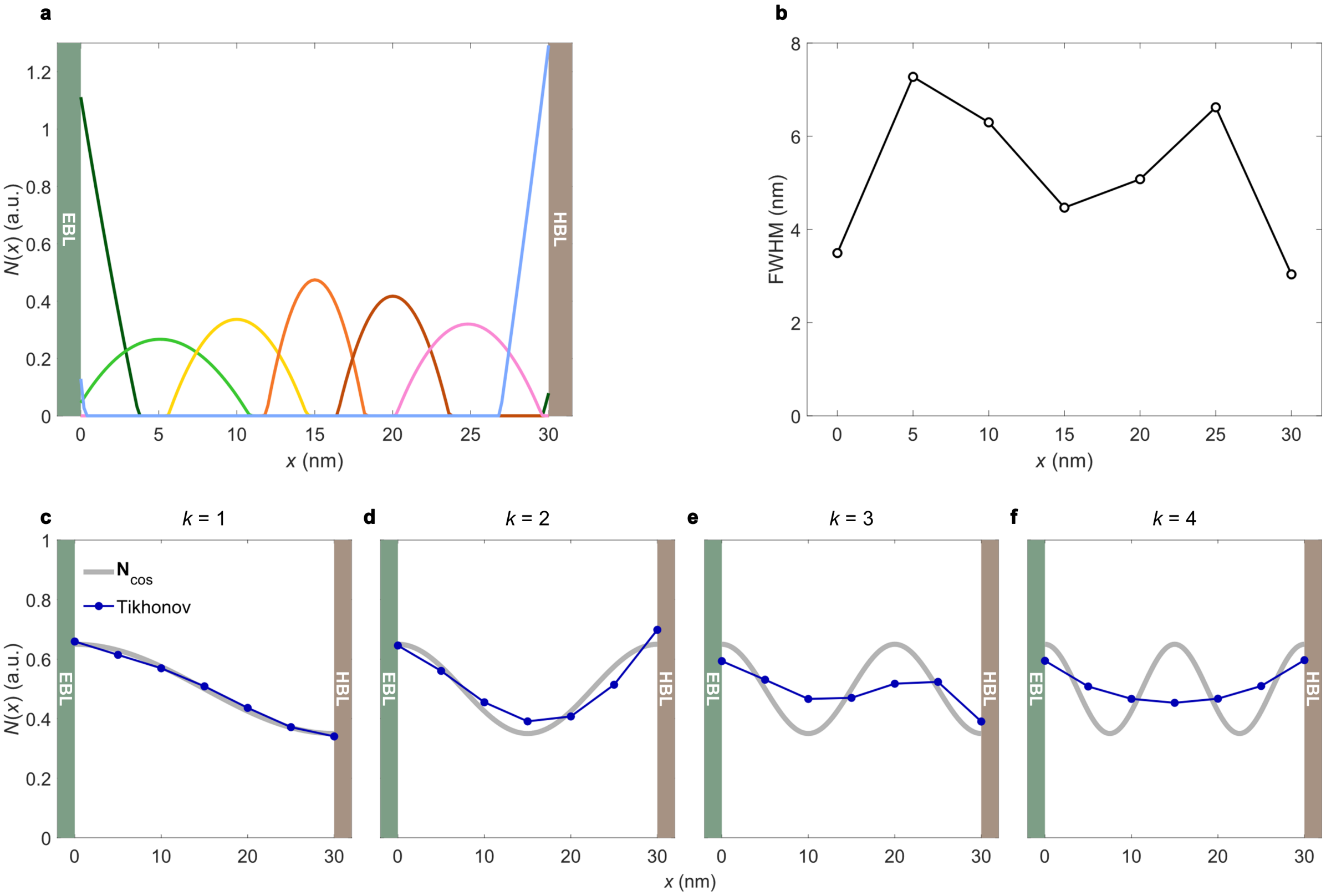

**Fig. S28 | Point-broadening and spatial-frequency tests. a,** Tikhonov-regularized reconstructions of spectra generated from ideal delta-function profiles ($\delta(x)$ for $x$ = 0, 5, …, 30 nm) for $D_{ETL1}$. **b,** FWHM of the broadened reconstructed profiles. **c–f,** Prescribed cosine-modulated input profiles, and profiles reconstructed via Tikhonov regularization from noise-corrupted synthetic spectra ($\mathbf{I}_{noisy}$, generated by adding 1% Gaussian noise to $\mathbf{I}_{EL} = \mathbf{A}_{ex}\mathbf{N}_{cos}$) for spatial harmonic orders (**c**) $k = 1$, (**d**) $k = 2$, (**e**) $k = 3$, and (**f**) $k = 4$.

While Tikhonov regularization is incorporated into S3D to reflect the continuity of the EZ and suppress noise-induced instabilities, this smoothness constraint broadens sharp spatial features. As shown in **Figs. S28a, b**, when ideal delta-function profiles ($\delta(x$ = 0, 5, …, 30 nm))—as a worst-case test of regularization-induced broadening—are reconstructed for $D_{ETL1}$, the resulting peaks have FWHMs of 3.0–7.3 nm depending on $x$. Consequently, although $\Delta x = 5$ nm is adopted as a reconstruction grid based on basis-spectrum distinguishability, features narrower than this broadening are not resolved.

To determine the resolvable spatial-frequency limit under experimental noise, we further evaluated S3D using cosine-modulated test EZ profiles across harmonic orders $k$ = 1–4:

$$N_{\cos}(x) = 0.5 + 0.15 \cos\left(\frac{k\pi x}{L}\right), \tag{S8}$$

where $L = 30$ nm is the EML thickness and $k$ is the number of half-periods across the EML (**Figs. S28c–f**). For each order, the profile was reconstructed from a synthetic spectrum corrupted with 1% Gaussian noise. The first harmonic ($k = 1$, monotonic shifts across the EML; **Fig. S28c**) and the second harmonic ($k = 2$, central or ambipolar U-shaped distributions; **Fig. S28d**) are recovered. By contrast, higher-order harmonics ($k \geq 3$, half-period $\leq 10$ nm) are attenuated, which is attributable to the similarity of spectra from nearby positions together with the smoothness imposed by regularization. Fine multi-node ripples cannot be reconstructed (**Figs. S28e, f**).

The EZs of the devices studied here are smooth, low-order distributions ($k \leq 2$), consistent with the continuity expected from charge injection, transport, and exciton diffusion. S3D recovers such profiles, including asymmetric and U-shaped distributions, whereas fine ripples at $k \geq 3$ should not be interpreted as features resolved by S3D.